\documentclass{article}
\usepackage{algorithm}
\usepackage{algpseudocode}
\usepackage{appendix}
\usepackage{amsmath,amsthm}
\usepackage{amsfonts}
\usepackage{array}
\usepackage{graphicx}
\usepackage{blkarray}
\usepackage{soul}
\usepackage{amssymb}
\usepackage{comment}
\usepackage[table]{xcolor}
\usepackage{tabularray}
\usepackage[margin=1in]{geometry}
\usepackage{natbib}

\newtheorem{remark}{Remark}

\usepackage{relsize}
\usepackage{hyperref}
\usepackage{multirow}
\usepackage{mathtools}
\usepackage{bbm}
\usepackage{authblk}
\mathchardef\mhyphen="2D
\DeclareFontFamily{U}{mathx}{}
\DeclareFontShape{U}{mathx}{m}{n}{<-> mathx10}{}
\DeclareSymbolFont{mathx}{U}{mathx}{m}{n}
\DeclareMathAccent{\widehat}{0}{mathx}{"70}
\DeclareMathAccent{\widecheck}{0}{mathx}{"71}

\title{A Flexible Item Response Theory Framework for Analysis of Clinical Rating Scales using Gaussian Processes}
\author[1]{Fiona Murphy}
\author[2]{Fabiola La Gamba}
\author[2]{Konstantinos Sechidis}
\author[1]{Alessio Benavoli}

\affil[1]{School of Computer Science and Statistics, Trinity College Dublin, Dublin, Ireland}
\affil[2]{Novartis, Basel, Switzerland}
\date{} 

\begin{document}

\maketitle

\begin{abstract}
    Standard Item Response Theory (IRT) models used for the design and analysis of clinical rating scales assume a linear mapping from the latent subject-specific variables to the latent continuous response values, where the observational model transforms these continuous responses to the observed discrete, ordered item responses. Using Gaussian Processes (GP), a nonparametric Bayesian approach to function estimation, the linearity assumption can be relaxed, enabling more flexible estimation of Item Response Functions (IRF). We thus propose using a GP-based IRT framework for assessing clinical rating scales. Monotonicity is a key assumption within the context of clinical rating scales, such that we extend an existing GPIRT model to the monotone $\text{GPIRT}_\text{m}$ model, which enforces monotonicity in estimation of the IRFs. We compare the GPIRT models to the standard parametric IRT model used for clinical rating scales via a simulation study, demonstrating improvement in the estimation of IRFs. Additionally, we apply the GPIRT models to the Movement Disorder Society's Unified Parkinson Disease Rating Scale, showing the utility of the monotone model in real-world data, as well as how conclusions about item information are impacted by IRF estimation under the $\text{GPIRT}_\text{m}$ model. Finally, we introduce a novel perspective on item information, defined by predictive contribution estimated via a leave-one-out experiment.
\end{abstract}

\section{Introduction}

Clinical rating scales are a prominent tool for the measurement of disease severity and progression, serving both clinicians and clinical trial researchers alike. Most scales consist of questionnaires, designed to assess the severity of various symptoms or components of a disease, by which an overall disease severity can be estimated. Questions usually elicit discrete ordinal responses from patients or practitioners, where a symptom's severity increases (or decreases) with increasing category of response (e.g. least severe $=0$, most severe $=4$). The accuracy of clinical rating scales in measuring a patient's underlying disease severity is crucial from a patient care perspective, as well as for use in clinical trials \citep{swan_measuring_2023, patel_clinical_2021}. 

Item Response Theory (IRT) is a framework for the design and evaluation of tests, with widespread use in psychometrics and educational settings, but has increasingly been adopted within clinical studies \citep{thomas_advances_2019}. IRT assesses the relationship between a subject's latent score, or disease severity, and their responses to a series of items. This is done probabilistically, such that the probability of response class is a function of the subject-specific latent variable and item-specific parameters. IRT models are thus typically parametric, where an assumed functional form and fixed, predetermined parameters are used to describe the relationship between the latent disease severity and item responses. This function is known as the item response function (IRF), and can be estimated given the observed responses. The IRT framework may also be used to assess the informativeness of an item, or how much an item reveals about the latent disease severity being estimated. A standard approach in IRT for assessing an item's informativeness is to use the IRF to evaluate the Fisher information of the item with respect to the latent disease severity, known as the item information \citep{baker_irt_2004}. 

Due to the often ordinal, polytomous nature of clinical rating scale data, the Graded-Response Model (GRM) \citep{graded_response_samejima} has typically been used within studies of these scales. The GRM is a parametric model, assuming a linear relationship in the model of latent disease severity and response class, where maximum-likelihood estimation is typically used to acquire model parameter estimates. In the context of clinical rating scales, it is natural to assume monotonicity: a patient with more severe disease should be at least as likely to respond in a higher (more severe) category. While the GRM satisfies this assumption, the assumption of linearity may be overly simplistic and unnecessarily restrictive. As such, there is a need for more flexible approaches to learning the latent IRFs, while maintaining the structural and clinical assumption of monotonicity. Furthermore, it is useful to approach IRT modelling from a Bayesian perspective, such that uncertainty quantification can naturally be included in estimates of IRFs and item information, supporting high-fidelity clinical trial analyses. 

In this work, we propose using a Gaussian Process Item Response Theory (GPIRT) framework for the analysis of clinical rating scale data. Gaussian Processes (GP) are non-parametric models that enable flexible modelling of potentially nonlinear item response functions, and were first applied to IRT by \cite{duck-mayr_gpirt_nodate}. We extend their work by introducing a constrained GPIRT model that estimates IRFs consistent with the monotonicity constraint. This is done by exploiting a finite-dimensional GP representation to ensure that the estimated IRFs are globally monotonic. GPs are also Bayesian models, such that we can obtain a posterior distribution over the latent IRFs and other model-specific parameters. This uncertainty quantification can then be propagated into the evaluation of item information, making the GP-based model advantageous for robust measurement of item information. 

An additional contribution of this work is a novel approach for measuring how informative an item is, based on prediction. If an item carries information about the latent disease severity, removing it from the scale should make the responses to the remaining items more difficult to predict. We quantify this by comparing the leave-one-out predictive performance of the model fitted with and without each item using the approximation technique of \cite{vehtari_practical_2017}, and we test whether each item makes a significant contribution to predictive performance.

To assess the benefit of the GPIRT framework in assessing clinical rating scales, we first conduct a simulation study, comparing the simulated IRF recovery across the GRM, monotone $\text{GPIRT}_\text{m}$ model, and an unconstrained $\text{GPIRT}_\text{SE}$ model (using a squared-exponential kernel). We additionally test the methods on a real clinical rating scale dataset, which especially highlights the utility of the monotone model within the design and assessment of real-world rating scales.

\subsection{Case Study: MDS-UPDRS}

Clinical rating scales are widely used in clinical trials and are particularly common in neurological diseases and disorders, where they are often used to construct clinical endpoints. For example, the International Parkinson and Movement Disorder Society's Unified Parkinson Disease Rating Scale (MDS-UPDRS) is the most widely used scale for clinical assessment of Parkinson's Disease (PD) \citep{ramaker_systematic_2002}. The MDS-UPDRS consists of 65 items across four subscales. A typical endpoint derived from a rating scale is the sum of the individual item scores (Sum of Item Scores or SIS), producing a single endpoint that relies equally on all items. However, the symptoms of PD may not progress at the same rate, such that some items may reveal more information about disease severity at different stages of disease progression. There has been recent analysis of whether the existing rating scale and SIS-based endpoints lack sensitivity to certain stages of PD \citep{buatois_item_2017, renault_2019}. A central task in the construction of clinical endpoints, as well as the design and analysis of clinical rating scales, is thus to measure how informative the items, both as a set and individually, are about the underlying disease severity being measured. 

Recent works have used IRT modelling to assess item information from neurological disease rating scales, including the MDS-UPDRS. \cite{tosin_item_2020} and \cite{guo_using_2023} use IRT to investigate whether separating MDS-UPDRS motor examination items into tremor and non-tremor subcategories improves item informativeness. \cite{vandemeulebroecke_longitudinal_2017} proposes a longitudinal IRT model to assess which cognitive domains are most informative as indicators of cognitive decline in elderly subjects, while \cite{buatois_item_2017} uses longitudinal IRT modelling to assess PD progression, demonstrating that IRT analyses consistently improve power for detecting drug effect on PD via a simulation study. \cite{luo_dissecting_2022, zou_application_2022} investigate how a multidimensional latent variable can improve longitudinal IRT models for PD.

\section{Classical IRT Approach}

Clinical rating scale data typically consist of discrete, ordinal responses to a series of $J$ items across $N$ subjects, i.e a matrix of responses may be defined as $Y = [Y_{1},\dots, Y_J]^\top$ where each $Y_j$ is an $N$ dimensional vector of responses associated with item $j$. The latent disease severity is a continuous variable $\theta$, such that $\boldsymbol {\theta} = [\theta_1, \dots, \theta_N]^\top$ is the vector of latent variables associated with each subject $i=1,\dots,N$. Commonly, $\theta$ is assumed to be unidimensional, $\theta \in \mathbb{R}$, such that there is only one latent attribute being measured. For the multidimensional case, $\theta\in \mathbb{R}^d$ represents $d$ different underlying attributes, for example different aspects of a disease, that are measured by the item responses. In this study, we will adhere to the unidimensionality assumption. In IRT modelling, the latent subject parameter is typically assumed to follow a standard normal distribution, $\theta \sim \mathcal{N}(0,1)$, for scale identifiability \citep{baker_irt_2004}. 

In IRT, the relationship between the latent disease severity and discrete observations is explained probabilistically,
\begin{equation}
    P(Y_{ij} = k|f_j, \theta_i) = \sigma(f_j(\theta_i)),
\end{equation}
where an inverse link function $\sigma$ transforms the latent predictor output $f_j(\theta_i)$ to a probability of response class for $k = 1, \dots, K$ response classes. The type of inverse link function depends on the type of input data (e.g. dichotomous, polytomous). The function $\sigma(f_j(\theta_i))$ is referred to as an Item Response Function (IRF), and thus for a set of items, there is a unique IRF per item. Table \ref{tab:notation} summarises the IRT notation.

\begin{table}[h!]
\centering
\begin{tabular}{ll}
\hline
\textbf{Symbol} & \textbf{Description} \\
\hline
$N$ & Number of subjects\\
$J$ & Number of items\\
$K$ & Number of response categories \\
$Y \in \{1,\dots,K\}^{N\times J}$ & Matrix of ordinal responses across $N$ subjects, $J$ items, and $K$ categories\\
$Y_j \in \{1,\dots,K\}^{N\times 1}$ & Responses for item $j$ across all subjects\\
$Y_{ij} \in \{1,\dots,K\}$ & A response for subject $i$ and item $j$\\
$Y_{-ij} \in \{1,\dots,K\}^{NJ-1}$ & Set of $NJ -1$ responses, excluding the response for subject $i$ and item $j$\\
$\theta$ & Latent subject-specific disease severity \\
$f_j(\theta)$ & Latent predictor \\
$\sigma(f_j(\theta))$ & Item Response Function (IRF) \\
$a_j \in \mathbb{R}$ & Item discrimination\\
$\{b_{j,k}\}_{k=1}^{K-1} \in \mathbb{R}$ & Item difficulty parameters (cutpoints)
\end{tabular}
\caption{Item Response Theory notation and descriptions.}
\label{tab:notation}
\end{table}

\subsection{Graded Response Model}
As clinical rating scale data is typically ordered and polytomous, the IRT model that is commonly applied in this context is the Graded Response Model (GRM) \citep{graded_response_samejima}. In the GRM, the cumulative probability of response class is defined as,
\begin{equation}
    \label{grm_link}
    P(Y_{ij} \geq k| \theta_i) = \sigma(a_j(\theta_i - b_{j,k})).
\end{equation} 
The link function may be the logistic function,
\begin{equation}
     \sigma(a_j(\theta_i - b_{j,k})) = \frac{e^{a_j(\theta_i - b_{j,k})}}{1 + e^{a_j(\theta_i - b_{j,k})}}
\end{equation}
or probit function, 
\begin{equation}
    \sigma(a_j(\theta_i - b_{j,k})) = \Phi(a_j(\theta_i - b_{j,k})) = \int_{-\infty}^{a_j(\theta_i - b_{j,k})}\mathcal{N}(\varepsilon; 0,1)d\varepsilon,
\end{equation}
such that $\Phi$ is the CDF of the standard normal distribution.
The parameter $a_j \in \mathbb{R}$ is the item discrimination parameter, where a higher value indicates a greater ability to distinguish probability of response class between subjects who are close on the latent variable continuum. The set of difficulty parameters, or \textit{cutpoints}, $\{b_{j,k}\}_{k=1}^{K-1} \in \mathbb{R}$ represent the thresholds at which a subject has equal probability of responding with the current class $k$ or the subsequent class $k+1$. The extremes $b_{j0}, b_{jK}$ are set to $-\infty, \infty$. These cumulative probabilities can be converted into probability of answering with class $k$ as
\begin{align}
    &P(Y_{ij} = k|\theta_i) = P(Y_{ij} \geq k|\theta_i) - P(Y_{ij} \geq k + 1|\theta_i),\\
    &= \sigma(a_j(\theta_i - b_{j,k})) - \sigma(a_j(\theta_i - b_{j,k+1})).
\end{align}

 In the GRM, there is thus an assumption of linearity as the latent predictors are defined by the linear equation
 \begin{equation}
     f_j(\theta_i) = a_j(\theta_i - b_{j,k}).
 \end{equation}
 Additionally, the GRM follows the assumption of local independence, which states that responses across items are conditionally independent given a subject's underlying latent trait. This assumption, coupled with independent item-level parameters, implies the factorised form of the conditional likelihood for all item-responses,
\begin{equation}
    p(Y|\mathbf{f}, \boldsymbol{\theta}) = \prod^N_{i=1}\prod_{j=1}^Jp(Y_{ij}|f_j, \theta_i),
\end{equation}
where $\mathbf{f} = [\mathbf{f}_1, \dots, \mathbf{f}_j]$ is the vector of latent predictor outputs across items and subjects, such that $\mathbf{f}_j = [f_j(\theta_1), \dots, f_j(\theta_N)]$.
In summary, the item parameters of the GRM are $\boldsymbol{\psi} = \{\{a_j\}_{j=1}^J, \{b_{j,k}\}_{j,k=1}^{J,K-1}\}$ and are commonly estimated via Marginal Maximum Likelihood  Estimation using Expectation Maximisation  algorithms \citep{bock_marginal_1981}, yielding point estimates of each parameter. 
The posterior for the latent subject variable $\theta_i$ is defined as $p(\theta_i \mid Y_{i}, \boldsymbol{\hat{\psi}})$, and can be summarised, for example, via the expectation of the posterior $\hat{\theta}_i = \mathbb{E}[\theta_i \mid Y_i, \boldsymbol{\hat{\psi}}]$.

\section{Gaussian Process IRT Model}
\subsection{Gaussian Process}

Gaussian processes \citep{rasmussen2006gaussian} are a nonparametric method for estimating a probability distribution over a function, $f: \mathbb{R}^d \rightarrow \mathbb{R}$. The function $f$ may be specified for input $\mathbf{x}\in \mathbb{R}^d$ with a GP prior as 
\begin{equation}
    f \sim GP(\mu(\mathbf{x}), k(\mathbf{x}, \mathbf{x}')).
\end{equation}
The mean function $\mu(\mathbf{x})$ defines the prior expectation of the GP, and is often specified as zero. The kernel function $k(\mathbf{x},\mathbf{x}') = \operatorname{cov}(f(\mathbf{x}), f(\mathbf{x}'))$ defines the covariance between the function outputs; thus, the properties of the selected kernel function impact the properties of the estimated function. A standard kernel function in GP modelling is the Squared Exponential (SE) kernel \citep{rasmussen2006gaussian}[Ch. 4, Sec. 2], 
\begin{equation}
    \label{eq:SE-kernel}
    k(\mathbf{x}, \mathbf{x}') = \tau^2 \exp \Bigg(\frac{-||\mathbf{x} - \mathbf{x}'||^2}{2\ell^2}\Bigg),
\end{equation}
which has two real-valued hyperparameters: the lengthscale $\ell > 0$ and the output scale $\tau>0$. For a finite number of inputs $X = [\mathbf{x}_1, \dots, \mathbf{x}_N]\in \mathbb{R}^{N \times d}$, the GP is a joint multivariate normal distribution over the inputs, i.e. $p(f(\mathbf{x}_1), \dots, f(\mathbf{x}_N))$ with the mean vector $[\mu(\mathbf{x}_1), \dots, \mu(\mathbf{x}_N)]$ and $N \times N$ kernel matrix, $K(X, X)$, with values $k(\mathbf{x}_i, \mathbf{x}_j)$ for the indices $i,j=1,\dots,N$.

As the GP defines a prior distribution over $f$, the Bayesian formalism describes how this distribution may be updated once data has been obtained to compute a posterior distribution,
\begin{equation}
    p(f|X, \mathbf{y}) = \frac{p(\mathbf{y}\mid f, X)p(f)}{p(\mathbf{y})},
\end{equation}
where $\mathbf{y} \in \mathbb{R}^n$ are the noisy observations.
For a Gaussian observational model, the posterior has analytical form; however, GPs may be still be utilised when the likelihood is non-Gaussian by using numerical methods to approximate the posterior. 

The mean, kernel, and likelihood parameters define the model hyperparameters $\boldsymbol{\psi}$, and hyperparameter tuning is performed by maximising the marginal-likelihood of the GP $p(\mathbf{y}|X,\boldsymbol{\psi}) = \int p(\mathbf{y}\mid f, X,\boldsymbol{\psi})p(f\mid X,\boldsymbol{\psi})df$. The intractability of the integral in the marginal-likelihood when the likelihood is non-Gaussian, which prohibits analytical evaluation of the posterior, thus also precludes optimizing the exact marginal-likelihood, such that alternative approximation techniques may be used for hyperparameter tuning. We elaborate on these techniques in the subsequent section. 

\subsection{Incorporating GPs into the IRT Framework}

The incorporation of GPs into IRT modelling was first proposed in \cite{duck-mayr_gpirt_nodate}. The observational model for the GPIRT model resembles that of the GRM, where observations are associated with a particular latent subject-specific variable via an ordered logistic or ordered probit likelihood function\footnote{In this study, we employ the ordered probit likelihood for the GP-based method.}, 
\begin{equation}
    \label{eq:ordered_log_like}
     P(Y_{ij} = k|f_j, \theta_i) = \begin{cases}
    1 - \sigma(f_j(\theta_i) - b_{j,k})& k = 1 \\[6pt]
    \sigma(f_j(\theta_i) - b_{j,k-1}) - \sigma(f_j(\theta_i) - b_{j,k})& 1 < k < K\\[6pt]
    \sigma(f_j(\theta_i) - b_{j,k-1})& k= K.
    \end{cases}
\end{equation}
 Additionally, as is common in IRT modelling, the GPIRT model uses a standard normal prior $\theta \sim \mathcal{N}(0, 1)$, to aid with identifiability of the latent $\theta$. 

However, instead of assuming the functional form of the latent predictor $f_j(\theta)$, a more flexible approach is to place an independent GP prior on each item's latent function,
\begin{align}
    \label{eq:GP_IRF_prior}
    f_j \sim GP(\mu_j(\theta), k_j(\theta, \theta')), \qquad j=1,\dots,J,
\end{align}
where $\mu_j(\theta)$ is the mean function and the kernel function $k_j(\theta, \theta')= \operatorname{cov}(f_j(\theta), f_j(\theta'))$ defines the covariance between the latent predictor outputs given two subject variables. The GP prior for the set of items may be defined as $p(\mathbf{f}) = \prod_{j=1}^Jp(\mathbf{f}_j)$ due to the independent priors.

We denote the set of cutpoints for item $j$ as $\mathcal{C}_j=\{b_{j,k}\}_{k=1}^{K-1}$. The uncentered cutpoints are the cumulative sum of positive gap variables $\tilde{b}_{j,1}=0$ and $\tilde{b}_{j,k} = \tilde{b}_{j,1} + \sum_{i=2}^kd_{ji}$ for each $k>1$ \citep{chu_gaussian_2005}. We place a hierarchical prior on the raw cutpoints using a gap scale parameter $\gamma \sim \operatorname{HalfNormal}(10.0)$ shared across items, and independent raw gap parameters $\Delta_{jk} \sim \mathcal{N}(0,1)$. Positivity is enforced via $d_{jk} = \gamma\log(1+e^{\Delta_{jk}})$ to ensure the cutpoints are strictly increasing. The raw cutpoints are then centered for each item, $b_{j,k} = \tilde{b}_{j,k} - \frac{1}{K-1}\sum_{\ell=1}^{K-1}\tilde{b}_{j,\ell}$. This enables the cutpoints to estimate the transitions between response classes, while a separate parameter in the  latent predictor may govern identification of the IRF location on the latent $\theta$ scale. We will define the set of all cutpoints as $\mathcal{C} \coloneqq \{\mathcal{C}_j\}_{j=1}^J$.

The parameters defining the GPIRT model are then specified as $\boldsymbol{\theta}, \mathcal{C}, \mathcal{A}$, where $\mathcal{A}$ may, for the moment, be understood as the set of mean- and kernel-specific hyperparameters, depending on their chosen representations. By conditioning on the item responses, we obtain a joint posterior distribution over the model parameters and the GP outputs $\mathbf{f}$,
\begin{equation}
    \label{eq:exact_gp_posterior}
    p(\mathbf{f}, \boldsymbol{\theta}, \mathcal{C}, \mathcal{A}\mid Y) \propto p(Y \mid \mathbf{f},\boldsymbol{\theta}, \mathcal{C}, \mathcal{A})p(\mathbf{f})p(\boldsymbol{\theta})p(\mathcal{C})\prod _{a\in \mathcal{A}}p(a).
\end{equation}
It follows that the marginal posterior over $\mathbf{f}$ is obtained via
\begin{equation}
    \label{eq:exact_marginal_gp_posterior}
    p(\mathbf{f}|Y) = \int p(\mathbf{f}, \boldsymbol{\theta}, \mathcal{C}, \mathcal{A}\mid Y) d\boldsymbol{\theta}d\mathcal{C}d\mathcal{A}.
\end{equation}
However, due to the non-Gaussian likelihood function, the posterior in Eq. \eqref{eq:exact_marginal_gp_posterior} is not available in analytical form. Various methods exist to approximate the posterior such as Markov Chain Monte Carlo (MCMC) methods \citep{neal_regression_1999} or variational inference \citep{blei_vi_2017}. In the proposed approach, we employ variational inference  to approximate the joint posterior in Eq. \eqref{eq:exact_gp_posterior}, in which the parameters of a Gaussian\footnote{A Gaussian variational distributional family is used in this model for conjugacy with the GP prior $p(\mathbf{f})$.} variational distributional family $q(\mathbf{z}) = \mathcal{N}(\mathbf{z}; \bf{m}, \bf{S})$ are optimised, where $\mathbf{z}$ are the model's latent variables. This is done by maximising a lower bound on the log marginal-likelihood, the evidence lower bound objective,
\begin{equation}
    \label{eq:elbo}
    \log p(Y) \geq \mathbb{E}_{q(\mathbf{z})}[\log p(Y, \mathbf{z}) - \log q(\mathbf{z})]
\end{equation}
such that $q(\mathbf{z})$ approximates the true posterior.  

\subsection{Monotonicity Constraint}

\begin{figure}[h!]
    \centering
    \includegraphics[width=0.7\linewidth]{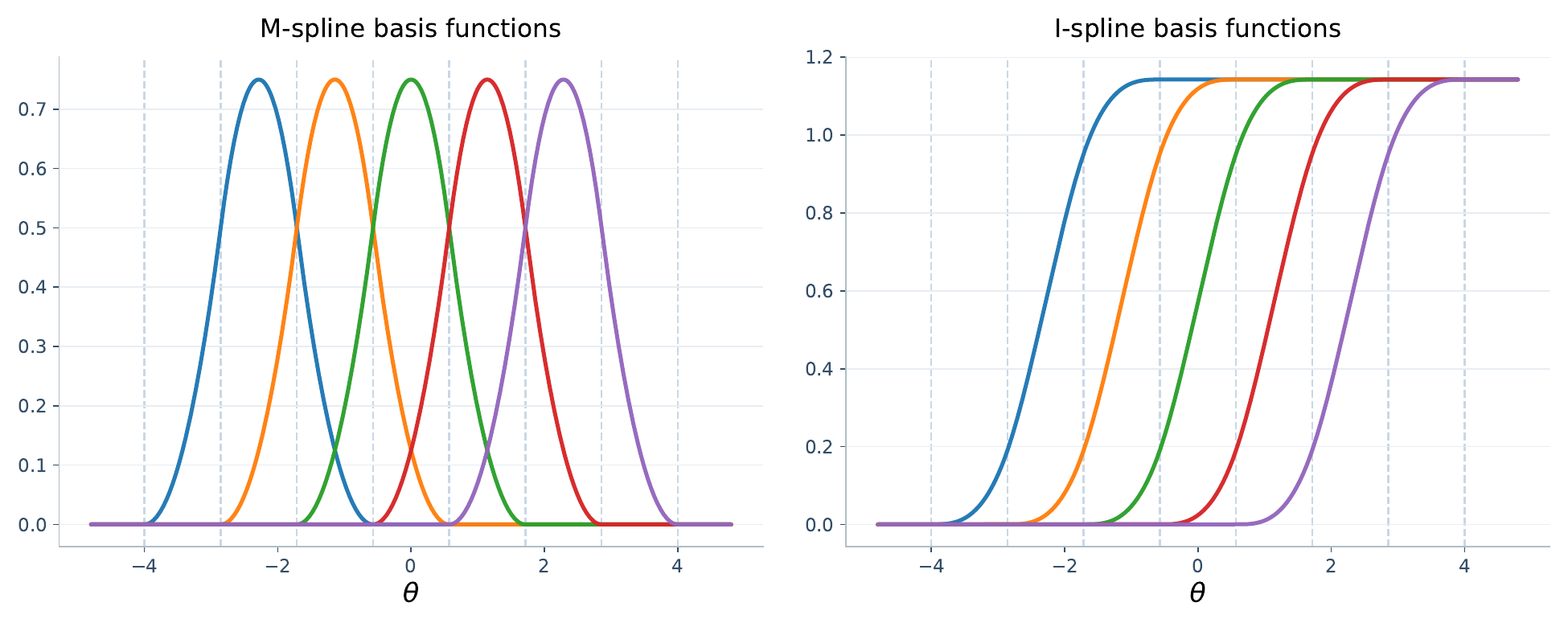}
    \caption{Order 3 M-spline and I-spline basis functions (unnormalised) defined using 8 equally spaced knots, with locations indicated by vertical dashed lines, defined on the interval $[-4, 4]$.}
    \label{fig:basis_functions}
\end{figure}

To adhere to the assumption of monotonically non-decreasing IRFs, we propose the $\text{GPIRT}_\text{m}$ model which incorporates a monotonicity constraint on the estimated IRFs. Several works propose incorporating linear equality constraints, such as monotonicity, into Gaussian processes via a finite-dimensional GP representation that enforces strict monotonicity across the entire input space \citep{maatouk_gaussian_2016, lopez-lopera_finite-dimensional_2018, lopez-lopera_high-dimensional_2022, benavoli_linear_2024}. For the estimation of monotonically increasing functions, these methods use a finite-dimensional kernel with I-spline basis functions. I-splines \citep{ramsay_monotone_1988} are integrated M-splines, $I_i(\theta \mid h, t) = \int_L^\theta M_i(u\mid h, t)du$, for order $h$ and a sequence of $l + h$ knots, $t = (t_1, \dots, t_{l+h})$, within the interval $[L, U]$, where $i=1,\dots, l.$ As M-splines are non-negative piecewise functions, the integrated M-splines are monotonic non-decreasing
as shown in Figure \ref{fig:basis_functions}. The exterior knots are defined as $t_1 = L, t_{l+h} = U$ and the knots are increasing, i.e. $t_1 < t_2 < \dots < t_{l+h-1} < t_{l+h}$. For the $\text{GPIRT}_\text{m}$ model we use unnormalised  I-splines constructed from order $h=3$ M-splines\footnote{We use order $3$ splines, such that both the latent predictor $f_j$ and its derivative $f_j'$ are smooth through the knot locations, yielding smooth item information curves, as discussed in Section \ref{sec:item_info}.} are used, such that the resulting basis function $I_i$ is piecewise cubic. We include the full definitions of the order 3 M-spline and I-spline basis in \ref{app:spline_def}.

Using a finite number of I-spline basis functions, the function $f_j(\theta)$ from Eq. \eqref{eq:GP_IRF_prior} is estimated by a linear combination of the basis splines and the parametric mean function $\mu_j(\theta)$,
\begin{equation}
    \label{eq:spline_gp}
    f_j(\theta) = \mu_j(\theta) + \sum_{r=1}^l\alpha_{jr}I_r(\theta),
\end{equation}
where the basis weights are distributed as $\boldsymbol{\alpha}_j \sim \mathcal{N}(\mathbf{0}, \widecheck{K}^{(j)}_{tt})$ and the kernel $\widecheck{K}^{(j)}_{tt} = [\check{k}_j(t_r, t_s)]_{r,s=1}^l$ defines the covariance across the basis weights given the knot locations. As $\boldsymbol{\alpha}_j$ are distributed according to a multivariate normal distribution (MVN), it follows that Eq. \eqref{eq:spline_gp} is a finite-dimensional GP with the I-spline kernel,
\begin{equation}
    k_j(\theta, \theta') = \sum_{r=1}^l\sum_{s=1}^lI_r(\theta)\check{k}_j(t_r, t_s)I_s(\theta'),
\end{equation}
and mean $\mu_j(\theta)$. The mean function is specified as the location parameter $\mu_j(\theta) = \beta_{0,j}$ with the prior $\beta_{0,j} \sim \mathcal{N}(0, 1)$. The kernel $\check{k}_j(t_r, t_s)$ is the SE kernel with item-specific kernel hyperparameters ($\tau_j^2$, $\ell_j$) as defined in Eq. \eqref{eq:SE-kernel}, used to represent the covariance function of the basis weights. 

\begin{algorithm}[!ht]
    \caption{Evaluating the monotone $\text{GPIRT}_\text{m}$ posterior}
    \label{alg:constrained_posterior}
    \begin{algorithmic}[1]
        \State {\bf Input:} $Y$ ordinal response data, $\mathbf{z} = \{\boldsymbol{\alpha}, \boldsymbol{\theta}, \boldsymbol{\beta_{0}}, \mathcal{C}\}$ set of latent variables, where $\boldsymbol{\alpha} \in \mathbb{R}^{l\times J}$ are the basis weights for $J$ items, $\boldsymbol{\theta} \in \mathbb{R}^{N}$ subject variables, $\boldsymbol{\beta_{0}} \in \mathbb{R}^{J}$ mean, $ \mathcal{C} \subseteq \mathbb{R}^{J(K-1)}$ set of cutpoints for all items
        \State Evaluate the unconstrained approximate posterior distribution $q(\mathbf{z}) = \mathcal{N}(\mathbf{z}; \mathbf{m}, \mathbf{S})$ using variational inference
            \State \hspace{\algorithmicindent} {\bf Remark:} Add penalty $-\log(\Phi(\frac{\boldsymbol{\alpha}}{\nu}))$ to the ELBO during hyperparameter tuning 
        \State Sample from the truncated normal $q(\mathbf{z}\mid  \boldsymbol{\alpha}\geq 0)$ using LIN-ESS
    \end{algorithmic}
\end{algorithm}

The finite-dimensional GP representation in Eq. \eqref{eq:spline_gp} enables direct access to the basis weights. The posterior over the GP outputs $q(\mathbf{f})$ is induced by the posterior over the basis weights and location parameters $q(\boldsymbol{\alpha}, \boldsymbol{\beta_0})$. As the I-spline basis are monotonically increasing, enforcing monotonicity in the GP posterior $\mathbf{f}$ is therefore a matter of constraining the posterior spline coefficients to be positive, i.e. $\boldsymbol{\alpha}\geq 0$. This is done by conditioning the fitted variational posterior $q(\mathbf{z}) = \mathcal{N}(\mathbf{z}; \bf{m}, \bf{S})$ where $\mathbf{z} \coloneqq \{\boldsymbol{\alpha}, \boldsymbol{\theta}, \boldsymbol{\beta_{0}}, \mathcal{C}\}$ on the inequality constraint, 
\begin{equation}
    \label{eq:constrained_posterior}
    q(\mathbf{z}\mid \boldsymbol{\alpha}\geq 0).
\end{equation}
The constrained posterior is a truncated MVN distribution, which may be sampled from using Markov Chain Monte Carlo (MCMC) methods. In the $\text{GPIRT}_\text{m}$ implementation, we use linear elliptical slice sampling (LIN-ESS) \citep{GessnerKH2020}, an efficient approach for sampling from multivariate normal distributions subject to linear constraints. To encourage the unconstrained variational posterior toward the constrained space, a penalisation term is added to the ELBO for hyperparameter optimisation,
\begin{equation}
    \label{eq:penalized_elbo}
    \mathbb{E}_{q(\mathbf{z})}[\log p(Y, \mathbf{z}) - \log q(\mathbf{z})] - \log \Bigg(\Phi \Bigg(\frac{\boldsymbol{\alpha}}{\nu} \Bigg) \Bigg),
\end{equation}
where $\Phi(\frac{\boldsymbol{\alpha}}{\nu})$ converges to $\mathbbm{1}_{\{\boldsymbol{\alpha} > 0\}}$ as $\nu \rightarrow 0$ (this type of shape-constraint penalisation was proposed  in \cite{wang2016estimating}). The procedure for sampling from the constrained $\text{GPIRT}_\text{m}$ posterior is summarised in Algorithm \ref{alg:constrained_posterior}, while additional implementation details for the monotone $\text{GPIRT}_\text{m}$ model are included in \ref{app:mgpirt}.

\subsection{Evaluating Item Information}
\label{sec:item_info}

In the IRT literature, item informativeness is typically assessed via the Fisher information, or Item Information Curve (IIC), defined for the item-specific likelihood  $p_j(\theta) = P(Y_j \mid f_j, \theta)$ as
\begin{equation}
    \label{eq:fisher-information}
    \mathbb{I}_j(\theta) = \mathbb{E}\Bigg[\Bigg(\frac{\partial \operatorname{log}p_j(\theta)}{\partial f_j}\frac{df_j(\theta)}{d\theta}\Bigg)^2 \Bigg] =\sum\limits_{k\in  \mathcal{K}}\frac{(\frac{\partial p_{jk}(\theta)}{\partial f_j}\frac{df_j(\theta)}{d\theta})^2}{p_{jk}(\theta)}.
\end{equation}
 For the ordered probit likelihood, this reduces to:
 \begin{equation}
    \label{eq:fisher-info-probit}
    \mathbb{I}_j(\theta) = \sum_{k \in \mathcal{K}}\frac{(\phi(f_j(\theta) - b_{j,k-1}) - \phi(f_j(\theta) - b_{j,k}))^2}{\Phi(f_j(\theta) - b_{j,k-1}) - \Phi(f_j(\theta) - b_{j,k})}\Bigg(\frac{df_j(\theta)}{d\theta}\Bigg)^2,
\end{equation}
where $\phi(\cdot)$ is the standard normal density. Therefore, in order to evaluate the item information in Eq. \eqref{eq:fisher-info-probit}, we need to obtain the derivative of the latent predictor $f_j'(\theta) = \frac{df_j(\theta)}{d \theta}$. 

Under linearity of differentiation, the derivative of the GP $f_j(\theta)$ is also a GP \citep{rasmussen2006gaussian}[Ch. 9, Sec. 4]. Thus, there is an induced joint multivariate normal posterior $[f_j,f_j']$, from which we can evaluate matched samples of the latent predictor and its derivative $(f^{(s)}_j(\theta), f'^{(s)}_j(\theta))$. Evaluating the derivative samples can be done for any differentiable kernel, for example, see \ref{app:derivative} for how to sample from the analytical joint GP posterior when using the SE kernel. In the case of the finite-dimensional GP, Eq. \eqref{eq:spline_gp}, the derivative of each posterior sample can be directly evaluated using the posterior spline coefficients and M-spline basis, 
\begin{equation}
    \label{eq:derivative_gp}
    f'^{(s)}_j(\theta) = \sum_{r=1}^l\alpha^{(s)}_{jr}M_r(\theta),
\end{equation}
where the mean term $\mu_j(\theta) = \beta_{0,j}$ has no dependency on $\theta$ and is therefore excluded.
This permits the evaluation of  $\mathbb{I}_j^{(s)}(\theta)$ via Eq. \eqref{eq:fisher-info-probit} for each sample draw $s$, yielding a posterior distribution of item information curves and incorporating uncertainty quantification into its assessment.

The item information curves provide a local assessment of informativeness, that is, the location on the $\theta$ scale where the item is most discerning about changes in $\theta$. This local assessment is thus beneficial for ensuring the test set is informative at each location over the plausible range of latent subject variables. However, as a single summary metric of information, some IRT analyses use,
\begin{equation}
    \label{eq:int_info}
    A_j = \int_a^b \mathbb{I}_j(\theta)d\theta,
\end{equation}
over a specified range $(a,b)$, while the ratio,
\begin{equation}
    \label{eq:info_rank}
    r_j = \frac{A_j}{\sum_{j=1}^J A_j},
\end{equation}
has been used to rank item information \citep{vandemeulebroecke_longitudinal_2017,foubert-samier_item_2022}. Typically, the range $(a,b)$ is specified as the plausible range of $\theta$, (although an assessment of information coverage for subsets of the $\theta$ scale could be performed), but another approach is to define $A_j$ as the expected item information,
\begin{equation}
    \label{eq:expected_info}
    A_j = \mathbb{E}[\mathbb{I}_j(\theta)] = \int \mathbb{I}_j(\theta)p(\theta)d\theta,
\end{equation}
where $p(\theta)$ is the prior belief about the population of $\theta$, and the standard normal is a natural assumption given the usage of this prior in the IRT model. The population-weighted expected item information has previously been used in item-selection studies such as \citep{choi_comparison_2009}, and Eq. \ref{eq:expected_info} can be evaluated using Monte Carlo integration.
 
\subsection{Leave-One-Out Predictive Performance}

In this paper, we propose another approach to assessing item information for the entire latent $\theta$ scale is to evaluate the change in predictive performance of the item responses after removing one item from the set of training observations. Intuitively, each item contributes some amount of information to the estimation of the shared subject variable $\theta$. Removing a highly informative item will worsen estimation of $\theta$, in turn decreasing the predictive accuracy of responses to the other items, which rely on accurate estimation of the latent subject variable. Using Leave-One-Out Cross Validation (LOOCV), we can first assess the response-level LOO predictive performance of the full model, trained on all $J$ items, and the response-level LOO predictive performance for a reduced model that excludes one item $j$ for $j\in \{1,\dots,J\}$. The LOO predictive performances of the full and reduced models may then be compared to determine whether item $j$ is contributing predictive information to the test set.

For the full or reduced model, evaluating exact LOOCV at the response-level for $N$ subjects and $J$ items requires either $NJ$ or $N(J-1)$ model refits. As such, the approximate LOOCV procedure, Pareto-smoothed Importance Sampling Leave One Out (PSIS-LOO) \citep{vehtari_practical_2017}, may instead be utilised to reduce computational expense. PSIS-LOO enables stable approximation of the LOO predictive density by reweighting the posterior obtained from a single fit on the full dataset. 

To evaluate the LOO predictive performance for a model, we aim to evaluate the LOO predictive density ($p_{loo}$) for each held-out observed response,
\begin{equation}
    \label{eq:loo_predictive_density}
    p(Y_{ij}\mid Y_{-ij}) = \int p(Y_{ij} \mid f_j, \theta_i)p(\theta_i, f_j \mid Y_{-ij})d\theta_idf_j,
\end{equation}
where $Y_{-ij} \in \{1,\dots,K\}^{NJ -1}$ is the set of all item responses, excluding the response for subject $i$ and item $j$. The LOO log predictive densities across all $NJ$ subject-item responses ($N(J-1)$ for the reduced model) may be summed to form a single measure of the predictive performance of the entire dataset. This is the LOO expected log predictive density (ELPD), 
\begin{equation}
    \label{eq:elpd}
    \text{ELPD} = \sum_{m=1}^{NJ}\log p(Y_{m}\mid Y_{-m}),
\end{equation}
where $m=1,\dots,NJ$ indexes the pointwise predictive contributions across all subject-item observations.

PSIS-LOO approximates the $p_{loo}$ in Eq. \eqref{eq:loo_predictive_density} using importance sampling from the full posterior
\begin{equation}
    \label{eq:approx-lpd}
    p(Y_{ij}\mid Y_{-ij}) \approx \frac{\sum_{s=1}^Sw_{ij}^sp(Y_{ij}\mid f_j^s,\theta_i^s)}{\sum_{s=1}^Sw_{ij}^s},
\end{equation}
where $w_{ij}^s$ is the importance ratio,
\begin{equation}
   w_{ij}^s = \frac{1}{p(Y_{ij}\mid\theta^s, f_j^s)} \propto \frac{p(\theta_i^s, f_j^s\mid Y_{-ij})}{p(\theta_i^s,f_j^s\mid Y)}.
\end{equation}
In order to improve stability, Pareto smoothing is applied to the importance weights. The shape parameter associated with the Pareto distribution, $\hat{k}$, is used as a diagnostic for assessing the stability of the PSIS-LOO approximation \citep{vehtari_practical_2017}. It is noted that good performance may be achieved for $\hat{k}<0.7$, while $\hat{k}\geq 0.7$ suggests unreliable estimates. In this case, it is advised to instead sample directly from the LOO posterior rather than reweighting the full posterior.

To test the difference in predictive performance between the full and reduced models, we use Eq. \eqref{eq:approx-lpd} to evaluate the pointwise approximate $p_{loo}$ for each of the $NJ$ held-out observed item responses of the full model and $N(J-1)$ held-out observations of the reduced model. We will then evaluate the ELPD for the full and reduced models using Eq. \eqref{eq:elpd}. Because the reduced model has $N$ less $p_{loo}$ due to removing item $j$ from its training set, we exclude the $p_{loo}$ associated with item $j$ from the summation term for the full model, ensuring that $\text{ELPD}_{full}$ for the full model and $\text{ELPD}_{-j}$ for the reduced model reflect predictive performance on the same $N(J-1)$ data points. 

The difference $\Delta \text{ELPD} = \text{ELPD}_{full} - \text{ELPD}_{-j}$ is used to compare predictive performance, where the standard error for $\Delta \text{ELPD}$ is defined \citep{vehtari_practical_2017},
\begin{equation}
   \label{eq:se-elpd}
   SE(\Delta \text{ELPD}) = \sqrt{N(J-1)\operatorname{Var}_{m=1}^{N(J-1)}(\log p_{full}(Y_m \mid Y_{-m}) - \log p_{-j}(Y_m \mid Y_{-m}))},
\end{equation}
and $m=1,\dots,N(J-1)$. For large $NJ$, $\Delta \text{ELPD}$ is approximately normally distributed; therefore, a two-sided Z-test test may be used to determine whether the full or reduced model has significantly higher $\text{ELPD}$, or whether there is insufficient evidence of a predictive difference between the two models. As there will be $J$ model comparisons for each reduced model, a multiple comparisons correction should be applied to the hypothesis tests. We adapt the Bayesian approach for multiple comparisons proposed in \citep{benavoli_bayesian_2015}, which ensures the joint posterior probability of multiple model comparison hypothesis statements remains above a given significance level. Each item is assigned one of four possible decisions from the $\Delta \text{ELPD}$ hypothesis test: 
\begin{enumerate}
    \item $\Delta\text{ELPD} >0$ is significant $\rightarrow$ Item $j$ contributes predictive information to the full test set.
    \item $\Delta\text{ELPD} < 0$ is significant $\rightarrow$ The reduced model has better predictive performance; item $j$ is diminishing predictive ability of the test set.
    \item $\Delta\text{ELPD}$ in Region of Practical Equivalence (ROPE) $\rightarrow$ Item $j$ does not contribute significant predictive information to the test set.
    \item Results inconclusive. The hypothesis decision associated with item $j$ was rejected as insignificant by multiple comparisons correction.
\end{enumerate}
Details of the Bayesian multiple comparisons procedure are described in \ref{app:bayesian_multiple_comparisons}, while the full procedure for testing LOO predictive contribution for a test is concisely detailed in Algorithm \ref{alg:elpd_scoring}.

\begin{algorithm}
    \caption{LOO $\Delta ELPD$-based Hypothesis Test}
    \label{alg:elpd_scoring}
    \begin{algorithmic}[1]
        \State {\bf Input:} Responses $Y \in \{1,\dots,K\}^{N\times J}$
        \State Fit the full IRT model using all item responses, evaluating the vector of pointwise LOO log-predictive densities $\log p_{full}(Y_m\mid Y_{-m})$ for the $m=1,\dots,NJ$ observations using the Pareto-Smoothed Importance Sampling Leave-One-Out (PSIS-LOO) procedure
        \For {$j \in \{1,\dots,J\}$}
            \State Fit the reduced model using responses $Y_{-j}$ and evaluate the log-predictive densities $\log p_{-j}(Y_m\mid Y_{-m})$ 
            \Statex \hspace{\algorithmicindent} for the $m=1,\dots,N(J-1)$ observations 
            \State Exclude the pointwise log-predictive densities from the full model associated with item $j$
            \State Evaluate $\Delta \text{ELPD}_j = \text{ELPD}_{full} - \text{ELPD}_{-j}$
        \EndFor
        \State Perform $\Delta \text{ELPD}$-based hypothesis test for model selection with Bayesian multiple comparisons correction
        \State {\bf Returns:} Per-item decisions: (1) $\Delta\text{ELPD} > 0$ (positive predictive contribution) (2) $\Delta\text{ELPD} < 0$ (negative predictive contribution (3) $\Delta\text{ELPD}$ in ROPE (no significant predictive contribution) (4) Inconclusive result (non-significant by multiple comparisons)
    \end{algorithmic}
\end{algorithm}

\section{Simulation Study}

We compare the performance of the proposed monotone GPIRT model ($\text{GPIRT}_\text{m}$) to the Graded Response Model \citep{graded_response_samejima} and the GPIRT model with linear mean and SE kernel ($\text{GPIRT}_{\text{SE}}$) as proposed in \citep{duck-mayr_gpirt_nodate}. For the GRM, we use the \textit{multidimensional item response theory} (mirt) package in R \citep{chalmers_mirt_2012}, using the GRM setting, which is specified with a logistic link function. The $\text{GPIRT}_\text{m}$ model is implemented using the probabilistic programming language Pyro \citep{bingham2019pyro} built on PyTorch, and the $\text{GPIRT}_\text{SE}$ model is implemented using Pyro and GPyTorch \citep{gardner2018gpytorch}, a Gaussian Process modelling library built on PyTorch. The $\text{GPIRT}_\text{SE}$ model was implemented using a linear mean function $\mu_j(\theta) = \beta_{0j} + \beta_{1j}\theta$, and sparse variational inference \citep{hensman_scalable_2015}, leveraging sparse inducing points to reduce computational complexity. This model serves as an unconstrained baseline to the monotone GP, where the SE kernel enables flexible identification of nonlinear patterns, yet is not restricted to monotone estimates. Further implementation details for the $\text{GPIRT}_\text{SE}$ model are included in \ref{app:gp_se_vi}. 

\subsection{Data Generation}

We simulate a dataset with nonlinear latent predictors $f_j$ for each item, such that the resulting IRFs are monotone non-decreasing functions.
Item responses were simulated for $K=5$ categories, $N=500$ subjects, and $J=10$ items. The latent subject-variables $\theta$ were independently sampled from the standard normal distribution $\theta \sim \mathcal{N}(0, 1)$. The latent predictors were simulated according to the generating function
\begin{equation}
    \label{eq:dgp}
f_j(\theta) = 2sa_j \sigma\left(20(\theta- \delta_j+1.2)\right)
+ \sigma\left(20(\theta-\delta_j-1.2)\right) -1),
\end{equation}
where $a_j \sim \text{Uniform}(0.6, 1.5)$, $\delta_j\sim\mathcal{N}(0, 0.8)$, and the scale $s=10.0$. An ordered logistic observational model was used, resulting in monotone IRFs that plateau across an interval on the latent-subject scale. Cutpoints were simulated as sorted draws from a standard normal distribution, scaled by $s$, and with the addition of fixed, equally spaced offsets to ensure a minimum separation between adjacent cutpoints. The simulated dataset was evaluated across $50$ realisations of the data generating processes. 

\begin{remark}
This simulation illustrates a monotonic progression that cannot be precisely captured by a linear trend. The function produces a plateau across an interval, representing periods of stability between periods of progression, as can occur in clinical settings.
\end{remark}
\subsection{Item Response Function Recovery}

To assess how well the models recovered the latent subject abilities and item response functions, we fit the models on each of the 50 simulated realisations, where $20\%$ of responses were held-out, and evaluated several performance metrics. 
Following \citep{chen_dynamic_2025}, latent subject variable recovery was assessed using  $\rho(\boldsymbol{\theta}, \boldsymbol{\hat\theta})$: the Spearman's rank correlation coefficient between the vector of ground-truth simulated subject-variables $\boldsymbol{\theta}$ and the vector of estimated subject-variables $\boldsymbol{\hat\theta}$. Across models, $\boldsymbol{\hat{\theta}}$ was evaluated via the expectation over the posterior distribution of the latent subject variables. For the GRM, this was done numerically with quadrature, while the GP methods used posterior samples $\boldsymbol{\hat\theta} = \mathbb{E}_{p(\boldsymbol{\theta}|Y)}[\boldsymbol{\theta}] = \frac{1}{S}\sum_{s=1}^S\boldsymbol{\theta}^{(s)}$. The correlation coefficient is in the range $[-1.0, 1.0]$, such that a value of $1.0$ indicates that the subjects have been correctly ordered on the latent scale, while $-1.0$ indicates reversed ordering, and $0.0$ indicates no correlation.

Recovery of the estimated item response functions is evaluated via the Root Mean Square Error (RMSE) of the expected response curves for the $1000$ held-out responses, where the RMSE is defined as,
\begin{equation}
    \label{eq:rmse_formula}
    \text{RMSE} = \sqrt{\frac{1}{n}\sum_{i=1}^n(y_i - \hat{y}_i)^2},
\end{equation}
for $n$ observed (ground-truth) values $y_i$ and estimated values $\hat{y}_i$. The expected response curve for each item is defined as 
\begin{equation}
    \label{eq:expected_response}
    \mathbb{E}[Y_j\mid\mathbf{f}_j, \boldsymbol{\theta}, \mathcal{C}_j] = \sum_{k=1}^KkP(Y_{ij}=k\mid\mathbf{f}_j,\theta_i, \mathcal{C}_j),~~\text{for}~i=1,\dots,N,
\end{equation}
such that the expected response curves serve as a summary measure of the underlying IRFs. For the GRM, the estimated expected response curve is evaluated as $\mathbb{E}[Y_j \mid \hat{\psi}_j, \boldsymbol{\hat{\theta}}]$, where $\hat{\psi}_j$ are the MMLE estimates of the item-specific discrimination and difficulty (cutpoints) parameters.
For a comparable comparison to the GP models, we computed $\mathbb{E}[Y_j\mid \mathbf{\hat{f}_j}, \hat{\mathcal{C}}_j]$, where each $\hat{\bf{f}}_{j} = \frac{1}{S}\sum_{s=1}^S\mathbf{f}_j^{(s)}(\boldsymbol{\theta}^{(s)})$ and $\hat{\mathcal{C}}_j = \frac{1}{S}\sum_{s=1}^S\mathcal{C}_j^{(s)}$ were evaluated by averaging samples from the posterior. 

Finally, to assess predictive performance for the held-out responses, we assessed accuracy 
\begin{equation}
    \label{eq:accuracy}
    \frac{1}{n}\sum_{i=1}^n \mathbbm{1}(\hat{y}_i =y_i),
\end{equation}
and negative log-likelihood (NLL),
\begin{equation}
    \label{eq:nll}
    -\frac{1}{n}\sum_{i=1}^n\operatorname{log}\hat{p}_{i,y_i},
\end{equation}
where $\hat{p}_{i,y_i}$ is the predicted probability at the held-out response location $i$ for the observed response category $y_i$. 

\begin{table}[!h]
\caption{Comparison of predictive performance and expected response recovery between the GRM, monotone GPIRT ($\text{GPIRT}_{\text{m}}$), and GPIRT with SE kernel ($\text{GPIRT}_{\text{SE}}$) for the simulated dataset. The average and standard deviation of each metric across 47 realisations is reported.}
\begin{center}
\renewcommand{\arraystretch}{1.2}
\begin{tabular}{c|cccc}
\label{tab:model_fit_rmse}
 Model & Accuracy $\uparrow$ & NLL $\downarrow$ & $RMSE$($\mathbb{E}[Y|\mathbf{f}, \boldsymbol{\theta}, \mathcal{C}]$) $\downarrow$ & $\rho(\boldsymbol{\theta}, \boldsymbol{\hat\theta}) \uparrow$\\
\hline
GRM & $0.837 \pm 0.04$ & $0.498 \pm 0.10$ & $0.321 \pm 0.04$ & $0.950 \pm 0.03$ \\
$\text{GPIRT}_{\text{m}}$ & $0.842 \pm 0.04$ & $0.437 \pm 0.09$ & $ 0.307 \pm 0.04$ & $0.958 \pm 0.02$ \\
$\text{GPIRT}_{\text{SE}}$ & $0.855 \pm 0.04$ & $0.366 \pm 0.07$ & $0.273 \pm 0.04$ & $0.965 \pm 0.02$\\
\hline
\end{tabular}
\renewcommand{\arraystretch}{1.0}
\end{center}
\end{table}

Table \ref{tab:model_fit_rmse} reports these performance metrics for the GRM, $\text{GPIRT}_{\text{m}}$ model, and the unconstrained $\text{GPIRT}_{\text{SE}}$ model. The mean and standard deviations is reported for each metric across $47$ realisations of the dataset; $3$ of the original $50$ realisations were excluded from comparisons as the GRM did not converge on these runs. All models have high correlation between the estimated and ground-truth latent subject-variables, as shown by $\rho(\boldsymbol{\theta}, \boldsymbol{\hat\theta})$, demonstrating that the models are correctly ordering subjects on the latent $\theta$ scale. According to the correlation metric, $\text{GPIRT}_\text{SE}$ has the latent ordering of subjects best, followed by $\text{GPIRT}_\text{m}$, and then GRM.

A similar pattern is observed for both the IRF recovery and predictive performance metrics. Across the metrics $\text{GPIRT}_\text{SE}$ has the highest average accuracy, lowest average NLL, and lowest average RMSE for expected response curves, suggesting best predictive performance and recovery of the IRFs. The $\text{GPIRT}_\text{m}$ performs next-best across all metrics, outperforming the GRM. 

\begin{remark}
The fact that $\text{GPIRT}_\text{SE}$ can sometimes outperform $\text{GPIRT}_\text{m}$ on these recovery metrics has been observed before (see, for instance, \cite{lopez-lopera_finite-dimensional_2018} and, in particular, \cite{benavoli_linear_2024} for latent models). This can occur because imposing shape constraints restricts the class of functions the model can represent. Although $\text{GPIRT}_\text{SE}$ can perform better on these metrics, it does not enforce monotonicity and can therefore produce estimates that violate the monotonicity assumption, as shown in Section~\ref{sec:application_mdsupdrs}.
\end{remark}

\subsection{Novel Item Information Metric}

\begin{figure}[!h]
    \centering
    \includegraphics[width=\linewidth]{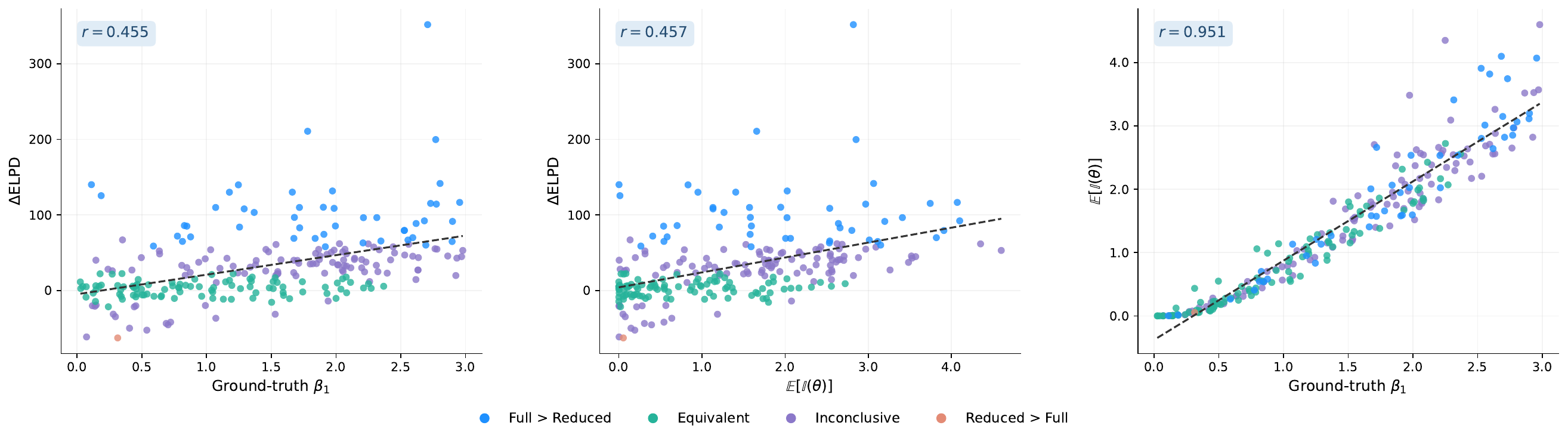}
    \caption{Results of the simulated LOO predictive performance experiment, where 25 realisations of a 10 item model were evaluated using Algorithm \ref{alg:elpd_scoring}. The panels report the Pearson correlation coefficient, and plot the relationship between the following: $\Delta \text{ELPD}$ vs ground-truth discrimination (left), $\Delta \text{ELPD}$ vs expected item information (middle), and expected item information vs ground-truth discrimination (right).}
    \label{fig:loo_simulation_results}
\end{figure}

We additionally conduct a simulation to validate the Leave-One-Out predictive performance algorithm for assessing item informativeness. In this experiment, we simulate a set of 10 items using a linear latent predictor. The item discrimination parameters $\beta_{1j}$ are generated from a Uniform distribution with bounds $[0, 3]$, the item locations are all fixed to $\beta_{0j}=0.0$, and the cutpoints are fixed and roughly centered as $\mathcal{C}_j = \{-1.0, -0.5, 0.5, 1.0\}$. For 25 realisations of this data-generating process, we evaluate Algorithm \ref{alg:elpd_scoring}, obtaining the $\Delta\text{ELPD}$ for each item $j$. Figure \ref{fig:loo_simulation_results} presents the results of this experiment, where we show a scatter plot and report the Pearson correlation coefficient for each pair among the ground-truth discrimination parameter $\beta_{1j}$, the estimated expected item information $\mathbb{E}[\mathbb{I}_j(\theta)]$, and each item's $\Delta\text{ELPD}$. With $25$ realisations and $10$ items, there are $250$ data points within each scatter plot. We also color each data point according to its corresponding decision from the hypothesis test, blue indicating $\Delta \text{ELPD} > 0$ is significant, red indicating $\Delta \text{ELPD} < 0$ is significant, green indicating $\Delta \text{ELPD}$ is in the ROPE, and purple indicating an inconclusive decision after correcting for multiple comparisons.

As expected, the right panel shows very high correlation ($r=0.951$) between the ground-truth discrimination parameter and the expected item information. For the $\Delta \text{ELPD}$-based comparisons, we still expect a positive correlation with the other metrics, as an item with high information about the latent $\theta$ in the standard Fisher information sense will likely also contribute to the predictive model. There is a moderate positive correlation ($r \approx 0.46$) in the left and middle panels; however, we note that the correlation is not as high as the discrimination parameter and expected information pairing.

As predictive contribution measures a different aspect of item informativeness, we do not expect $\Delta \text{ELPD}$ to exactly correlate with expected information or even item discrimination. For example, the informativeness of other items in a test set may partially influence an item's predictive contribution, i.e. several highly informative items may introduce a redundancy effect. In the left panel, we observe that not all high-discrimination items have significant predictive contribution to the test set. We also observe in the middle panel that some items with very little expected information still produce a positive $\Delta\text{ELPD}$ and positive predictive contribution decision, despite low expected item information. Additionally, in the right panel, we see that the predictive contribution decisions are mixed across the range of expected information and discrimination metrics, suggesting that the proposed hypothesis test is measuring a component of item information that is not clearly captured by these metrics. 

\section{Application: MDS-UPDRS}
\label{sec:application_mdsupdrs}

\subsection{Data}
The MDS-UPDRS is a clinical rating scale for Parkinson's disease. MDS-UPDRS responses were obtained from the Parkinson's Progression Marker Initiative (PPMI), an ongoing observational study funded in part by the Michael J. Fox Foundation for Parkinson's Research (MJFF). Responses were assessed from Part III of the MDS-UPDRS, the Motor Examination, which consists of 33 items. In the MDS-UPDRS, responses across all items fall into $K=5$ ordered response classes.

The data used in this analysis was downloaded on August 13th, 2026. Records with missing data were removed from this analysis. As a cross-sectional method, we assess the item response functions at one time instance; here, we present results for the baseline visit ($4505$ records). Given our unidimensionality assumption, we assessed the model separately on the tremor (10 items) and non-tremor (23 items) sub-categories within Part III of the MDS-UPDRS, as recommended in \citep{tosin_item_2020, guo_using_2023}, to prevent potential confounding of model fit due to a multidimensional $\theta$. Here, we present results for the tremor subcategory items -- 3.15(a,b) Postural Tremor Right/Left Hand (NP3PTRMR, NP3PTRML), 3.16(a,b) Kinetic Tremor Right/Left Hand (NP3KTRMR, NP3KTRML), 3.17(a-d) Rest Tremor Amplitude items (NP3RTARU, NP3RTALU, NP3RTARL, NP3RTALL, NP3RTALJ), and 3.18 Constancy of Rest Tremor (NP3RTCON). Supplementary results for the non-tremor items are included in the Appendix. 

\subsection{Results}

Figure \ref{fig:exp_response_real} shows the expected response curves recovered by the GRM, $\text{GPIRT}_\text{m}$, and $\text{GPIRT}_\text{SE}$ models for the 10 tremor items. The expected response curves for the non-tremor items are shown in \ref{app:real_results}, Figure \ref{fig:nontremore_exp_resp}. For the GP models, $2000$ posterior samples of the expected response curves were obtained, and a confidence region is shown. \ref{app:real_results} reports favorable MCMC convergence diagnostics for the $\text{GPIRT}_\text{m}$ model, as well as runtimes across the three models.

Visually, the $\text{GPIRT}_\text{m}$ model estimates some departures from the expected response curves estimated by the GRM, which can impact interpretation of these curves. For some items, such as the kinetic tremor items NP3KTRML and NP3KTRMR, the $\text{GPIRT}_\text{m}$ reveals a plateau across a range of $\theta$, as opposed to the constant increase of the GRM estimate. The $\text{GPIRT}_\text{SE}$ model also estimates different patterns in the expected response curves; however, for several items, the $\text{GPIRT}_\text{SE}$ model demonstrates a clear violation of the monotonicity assumption. 

\begin{figure}[!h]
    \centering
    \includegraphics[width=\linewidth]{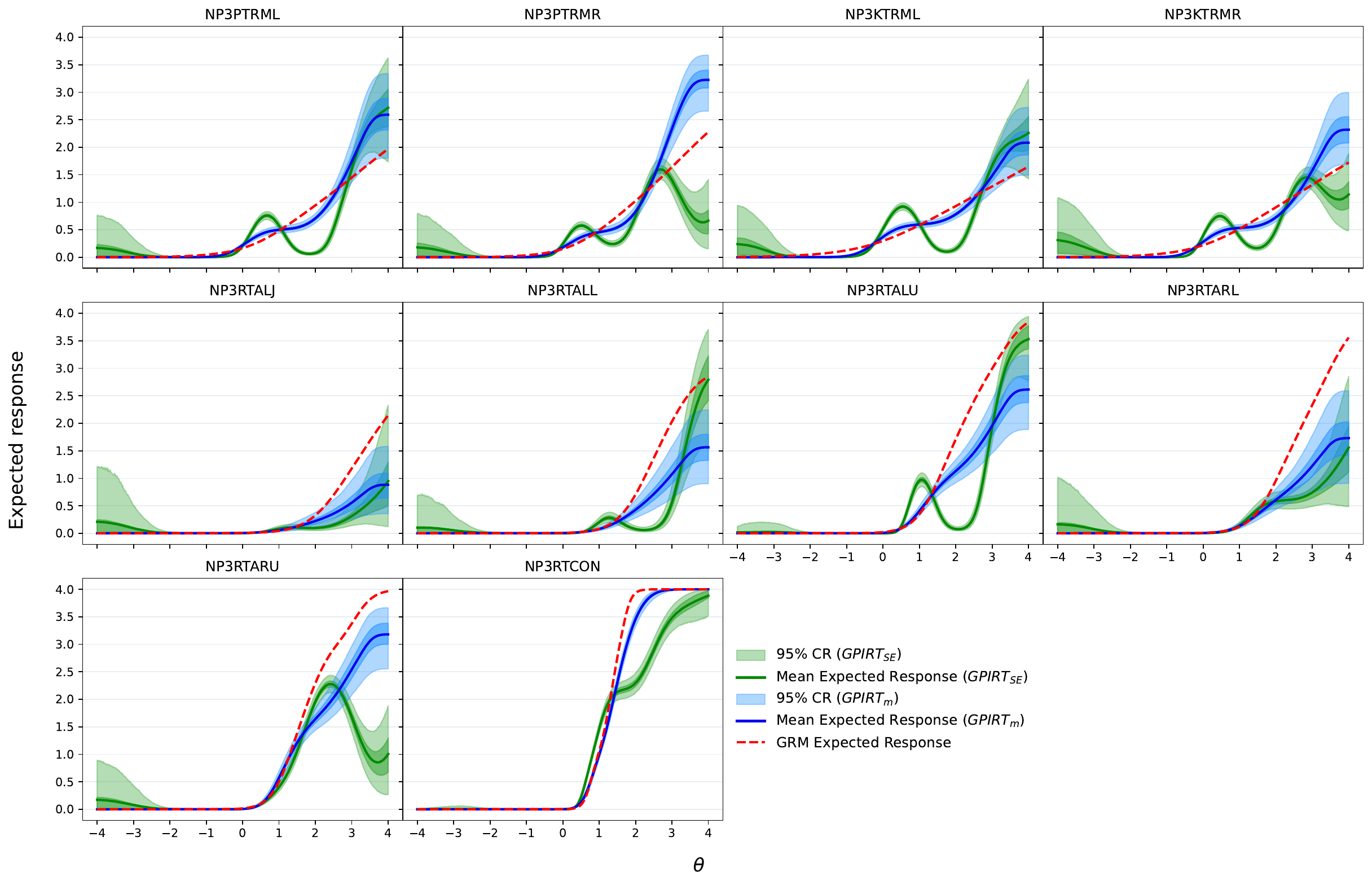}
    \caption{Expected response curves for the GRM (red), $\text{GPIRT}_{\text{m}}$ (blue), and $\text{GPIRT}_{\text{SE}}$ (green) models for MDS-UPDRS Part III tremor items at the baseline visit.}
    \label{fig:exp_response_real}
\end{figure}

To understand how the differences in estimated expected responses impact predictive performance for unobserved responses, we conducted a dropout experiment similar to that of the simulation study. In this experiment, we leave out $20\%$ of the training responses, ensuring that all responses for a single subject or item are not completely removed from the training data. Using the remaining training responses, we estimate the posterior probability of each response class at the posterior $\hat{\theta}_i$ subject locations. We assess the predictive performance using accuracy and NLL. 
Table \ref{tab:pred_performance_real} shows the accuracy and NLL for the held-out responses. The $\text{GPIRT}_\text{SE}$ has the highest accuracy, indicating better prediction of the observed responses, while the $\text{GPIRT}_\text{m}$ achieves the lowest NLL, indicating better probabilistic predictions. 

Despite the higher accuracy achieved by the $\text{GPIRT}_\text{SE}$, there is clearly a violation of the structural monotonicity assumption in the estimated the IRFs. The assumption of monotonicity is a clinically-based assumption in the context of disease rating scales, such that violations of this assumption may be considered invalid and unjustifiable. It is noted that although there is an assumption of monotonicity within PD items, some studies have found evidence that responses to tremor items may be longitudinally independent of disease progression due to very slow or near-constant progression, rather than a strict increase, over time \citep{louis_progression_1999}. However, the cross-sectional monotonicity assumption is generally  adhered to in clinical settings, where the GRM is the primary model used for PD assessment. If satisfying the monotonicity assumption is preferred, the $\text{GPIRT}_\text{m}$ model allows more flexible monotone estimates, where the item discrimination can vary with latent ability, compared to the GRM. In comparison, the $\text{GPIRT}_\text{SE}$ model has a predictive advantage and offers a potential alternative or exploratory model of the latent mechanism between tremor item responses and disease severity, albeit without adhering to the monotonicity assumption.  

\begin{table}[!h]
\caption{Comparison of predictive performance using $20\%$ holdout data from the MDS-UPDRS Part III tremor items at the baseline visit.}
\begin{center}
\renewcommand{\arraystretch}{1.2}
\begin{tabular}{c|cc}
\label{tab:pred_performance_real}
Model & Accuracy $\uparrow$ & NLL $\downarrow$ \\
\hline
GRM & $0.833 \pm 0.003$ & $0.430 \pm 0.012$\\
$\text{GPIRT}_{\text{m}}$ & $0.838 \pm 0.004$ & $0.414 \pm  0.013$ \\
$\text{GPIRT}_{\text{SE}}$ & $0.855 \pm 0.005$ & $0.424 \pm 0.020$
\end{tabular}
\renewcommand{\arraystretch}{1.0}
\end{center}
\end{table}

\begin{figure}[!h]
    \centering
    \includegraphics[width=\linewidth]{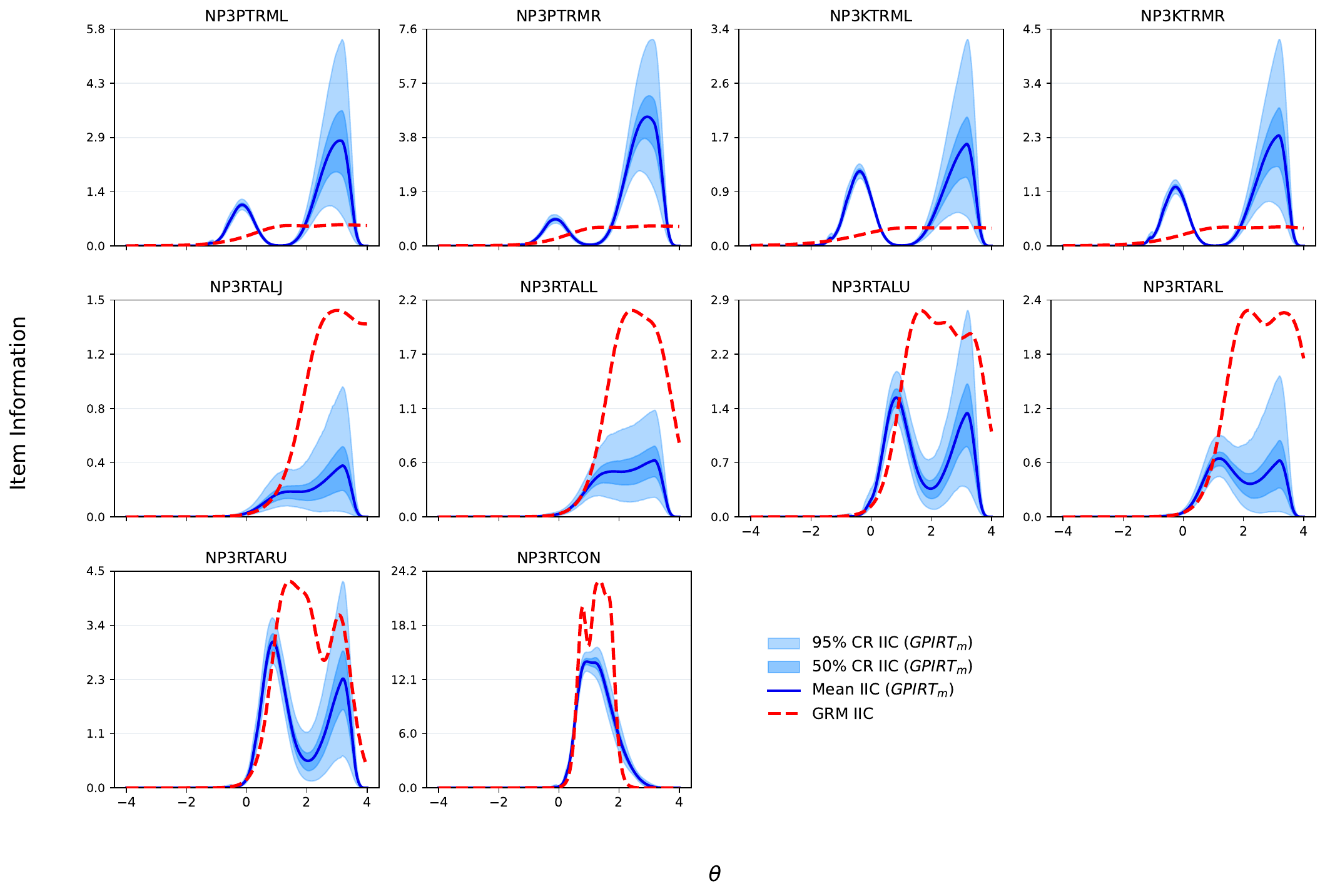}
    \caption{Item information curves (IIC) for the GRM, $\text{GPIRT}_{\text{m}}$, and $\text{GPIRT}_{\text{SE}}$ models for MDS-UPDRS Part III tremor items at the baseline visit. Each graph is depicted at its respective scale for visual effect.}
    \label{fig:iic_real}
\end{figure}

Under the assumption of monotonicity, we restrict the presentation of further results to the GRM and $\text{GPIRT}_\text{m}$ models. The accuracy of the predicted response class for the held-out responses is essentially the same between the GRM and $\text{GPIRT}_\text{m}$. However, the $\text{GPIRT}_\text{m}$ model has an edge in terms of probabilistic predictive performance, with a lower NLL.
Figure \ref{fig:iic_real} presents the item information curves for the GRM and $\text{GPIRT}_\text{m}$ models. It is observed that the items which exhibited ``plateau" behavior have distinct regions of information at different locations on the $\theta$ scale, compared to the uniformly shaped IICs estimated by the GRM. The change in functional form of the IIC changes the interpretation of where an item is informative on the latent $\theta$ scale.
\begin{figure}[!h]
    \centering
    \includegraphics[width=0.7\linewidth]{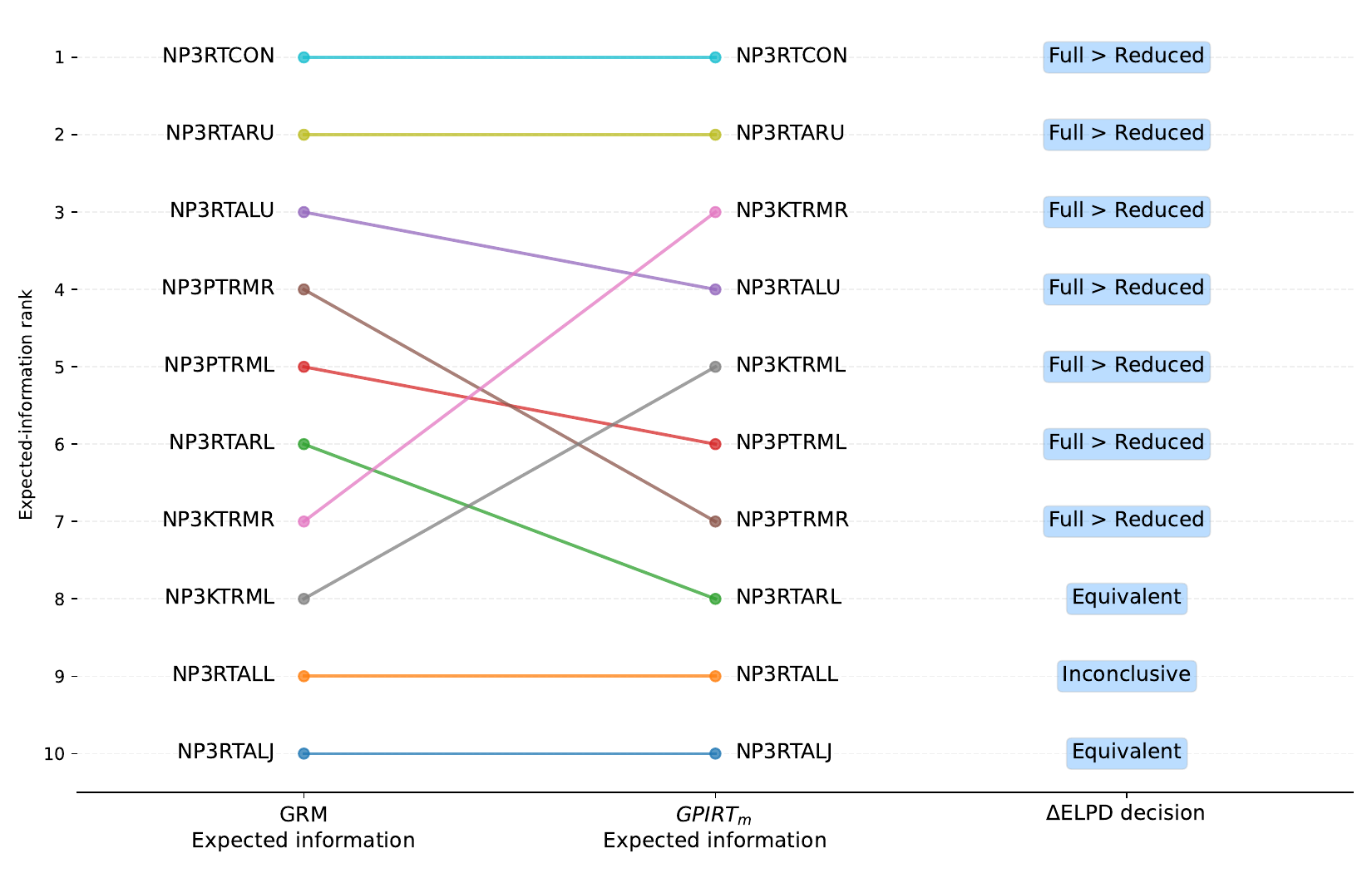}
    \caption{Slope graph of the item rankings by the GRM and $\text{GPIRT}_\text{m}$ for expected information, and decisions from the $\text{GPIRT}_\text{m}$ for $\Delta \text{ELPD}$-based hypothesis test. A decreasing or increasing line indicates the ranking changed between metrics, while a horizontal line indicates no change in ranking between metrics.}
    \label{fig:rank_slopegraph}
\end{figure}

We further evaluate information summary metrics such as the expected item information $\mathbb{E}[\mathbb{I}_j(\theta)]$ assuming a standard normal population, and the LOO predictive hypothesis test. Figure \ref{fig:rank_slopegraph} depicts a slope graph of the item information ranking for the GRM and $\text{GPIRT}_\text{m}$ by expected information, and the decisions from the $\Delta\text{ELPD}$-based hypothesis test. For item ranking by expected information, the two models agree on the most informative and least informative items. However, there is greater discrepancy between the models about the ranking of the items in the middle. For example, the GRM ranks the items NP3KTRMR and NP3KTRML as the 7th and 8th most informative items by expected item information, while the $\text{GPIRT}_\text{m}$ model ranks NP3KTRMR and NP3KTRML as the 3rd and 5th most informative. In this case, the ``plateau" pattern identified in the expected response curves for these items yielded distinct regions of high information, a departure from the GRM which also impacts expected information-based ranking of item information contribution.

We further note that under the $\Delta\text{ELPD}$-based hypothesis test, two of the three least informative items are in the ROPE, suggesting no significant predictive contribution to the test. Another item, NP3RTALL, had an inconclusive result due to the multiple comparisons correction, while the remainder of the items were determined to have significant predictive contribution. The pareto-k diagnostic was assessed for each LOO refit to ensure the PSIS-LOO $\text{ELPD}$ estimates were robust. Across $J$ model refits, the minimum percentage of $\hat{k} < 0.7$ for one fit (among $N(J-1)$ pointwise estimates) was $86\%$, with a maximum of $99\% ~\hat{k} < 0.7$ for one refit, suggesting that the PSIS-LOO provided an appropriate approximation of the hard LOO predictive densities. These results may be used in tandem with the expected information ranking to holistically assess items that may be contributing little total information to the test set, at this cross-section.

\section{Conclusions}

This work introduces a Gaussian process item response theory framework for assessing clinical rating scales. Incorporating nonparametric GPs into the classical IRT approach enables greater flexibility in the estimation of item response curves for clinical rating scale data, with demonstrated improvement in predictive performance for both simulated datasets and the real-world MDS-UPDRS Part III dataset.

We propose a monotone extension to the $\text{GPIRT}$ model introduced in \cite{duck-mayr_gpirt_nodate}, which enforces monotonic estimation of item response curves. This extension is consistent with the monotonicity assumption typically applied to clinical rating scales. In the simulations, the GP-based models recovered the ground-truth IRFs more accurately than the GRM, the current standard for IRT modelling of clinical rating scales. While the $\text{GPIRT}_\text{SE}$ had the best performance across the recovery metrics, this model is not restricted to monotone IRF estimation.

The utility of the monotone GPIRT over the unconstrained model is clearly exhibited through the real-world MDS-UPDRS Part III tremor dataset. There is a demonstrated impact on IRF estimation, where the $\text{GPIRT}_\text{{SE}}$ model introduces observable non-monotone artifacts in the recovered expected response curves. Although there is open research on the extent to which tremor items are differently related to disease progression than non-tremor items \citep{louis_progression_1999, tosin_item_2020}, the monotonicity assumption is still generally applied at the cross-sectional level. These non-monotone patterns are thus violations of the monotonicity assumption, contradicting clinical reasoning. Real world data could also have confounding effects, such as extreme-response bias \citep{dowling_measurement_2016}, in which the SE kernel may be more susceptible to overfitting the data with structurally invalid non-monotonic patterns. In these cases, we emphasize that the monotone GPIRT model serves as a flexible alternative to the GRM, and a robust extension to the unconstrained GPIRT model.

The improvements in IRF estimation have real impact on item information assessment, directly affecting the design and analysis of clinical rating scales. This is demonstrated in the MDS-UPDRS data, where differences in IRF estimation propagate to the estimated IICs and other item information-based metrics. The contribution of a GP-based IRT framework therefore extends beyond mere improvement in model fit, potentially altering conclusions about item informativeness. Finally, we introduce an additional perspective on item information based on predictive contribution, assessed via a LOO experiment, providing a more complete estimate of an item's contribution to the accuracy of the test.

In future work, the cross-sectional $\text{GPIRT}_\text{m}$ model may be extended to accommodate multidimensional input spaces, allowing for the estimation of multidimensional latent subject variables. Additionally, a typical objective in clinical rating scale analysis is to assess disease progression over time, such that a natural extension for the GP-based IRT framework is to incorporate GPs into a longitudinal model.

\section{Acknowledgments}
This publication has emanated from research
conducted with the financial support of Taighde
Éireann – Research Ireland Centre for Research Training in Artificial
Intelligence under Grant No. 18/CRT/6223.

Data used in the preparation of this article were obtained from the Parkinson’s
Progression Markers Initiative (PPMI) database (www.ppmi-info.org/data). For
up-to-date information on the study, visit www.ppmi-info.org. PPMI – a public-private partnership – is funded by the Michael J. Fox Foundation for Parkinson’s Research and funding partners, including 4D Pharma, Abbvie,
AcureX, Allergan, Amathus Therapeutics, Aligning Science Across Parkinson's, AskBio, Avid Radiopharmaceuticals, BIAL, BioArctic, Biogen, Biohaven,
BioLegend, BlueRock Therapeutics, Bristol-Myers Squibb, Calico Labs, Capsida Biotherapeutics, Celgene, Cerevel Therapeutics, Coave Therapeutics, DaCapo
Brainscience, Denali, Edmond J. Safra Foundation, Eli Lilly, Gain Therapeutics, GE HealthCare, Genentech, GSK, Golub Capital, Handl Therapeutics, Insitro,
Jazz Pharmaceuticals, Johnson $\&$ Johnson Innovative Medicine, Lundbeck, Merck, Meso Scale Discovery, Mission Therapeutics, Neurocrine Biosciences,
Neuron23, Neuropore, Pfizer, Piramal, Prevail Therapeutics, Roche, Sanofi, Servier, Sun Pharma Advanced Research Company, Takeda, Teva, UCB, Vanqua Bio,
Verily, Voyager Therapeutics, the Weston Family Foundation and Yumanity Therapeutics.

\bibliographystyle{apalike} 
\bibliography{refs}

\newpage

\appendix
\renewcommand{\thesection}{Appendix~\Alph{section}}

\section{Spline Basis Definitions}
\label{app:spline_def}

The order 3 M-splines and I-splines are defined \citep{ramsay_monotone_1988} as
$$
\begin{aligned}
    M_i(\theta) &= \begin{cases}
    \frac{(\theta - t_{i-1})^2}{(t_{i+1} - t_{i-1})(t_i - t_{i-1})}, & t_{i-1} \leq \theta \leq t_i, \\[12pt]
    
    \frac{(\theta - t_{i-1})(t_{i+1} - \theta)}{(t_{i+1} - t_i)(t_{i+1}-t_{i-1})} - \frac{(t_{i+2}-\theta)(\theta-t_i)}{(t_{i+1}-t_{i})(t_{i+2} - t_i)},   & t_i \leq \theta \leq t_{i+1}, \\[12pt]

     \frac{(t_{i+2} - \theta)^2}{(t_{i+2} - t_{i+1})(t_{i+2} - t_i)},   & t_{i+1} \leq \theta \leq t_{i+2}, \\[6pt]
    \end{cases}\\
    I_i(\theta) &= \begin{cases}
    \frac{(\theta - t_{i-1})^3}{3(t_{i+1} - t_{i-1})(t_i - t_{i-1})}, & t_{i-1} \leq \theta \leq t_i, \\[12pt]
    
    \frac{(t_i - t_{i-1})^2}{3(t_{i+1}-t_i)} + \frac{\frac{(t_{i+1}-t_{i-1})}{2}((\theta - t_{i-1})^2 - (t_i - t_{i-1})^2)) - \frac{1}{3}((\theta - t_{i-1})^2 - (t_i - t_{i-1})^2))}{(t_{i+1}-t_{i-1})(t_i - t_{i-1})}\\[6pt]
    + \frac{\frac{(t_{i+2} - t_i)}{2}(\theta - t_i)^2 - \frac{1}{3}(\theta - t_i)^3}{(t_{i+2} - t_i)(t_{i+1} - t_i)},   & t_i \leq \theta \leq t_{i+1}, \\[12pt]

     \frac{t_{i+2} - t_{i-1}}{3} - \frac{(t_{i+2} - \theta)^3}{3(t_{i+2} - t_{i+1})(t_{i+2} - t_i)},   & t_{i+1} \leq \theta \leq t_{i+2}. \\[6pt]
    \end{cases}
\end{aligned}
$$

\section{$\text{GPIRT}_m$ Implementation}
\label{app:mgpirt}
In the implementation of the spline kernel, we use $20$ knots, equally spaced over the interval $[-4, 4]$. Increasing the number of knots increases the flexibility of the kernel for learning nonlinear functions, although with increased computational expense. For the knot covariance, we use a SE kernel, equipped with lengthscale fixed to $1.0$ and trainable item-specific kernel scale $\tau_j^2$. 

We use stochastic variational inference (SVI) to optimise the model hyperparameters. We use a low-rank ($R=100$) MVN variational posterior distribution for the latent variables. A scheduled decay learning rate is used in SVI optimisation, with a starting value of $1e\mhyphen2$. We additionally anneal the value of $\nu$ in the soft-constraint penalty $\log\Phi(\frac{\boldsymbol{\alpha}}{\nu})$, from $1e\mhyphen1$ to $1e\mhyphen3$. We check convergence of the SVI by assessing whether the change in smoothed ELBO is less than $5e\mhyphen3$, after running for a minimum number of $6000$ steps in order to complete the annealing schedule. 

For sampling from the constrained posterior, we use $4$ LIN-ESS chains. We use no thinning, a burn-in of $1000$ and draw $500$ samples in each chain for a total of $2000$ samples. 

\section{Additional MDS-UPDRS Results}
\label{app:real_results}
\begin{figure}
    \centering
    \includegraphics[width=\linewidth]{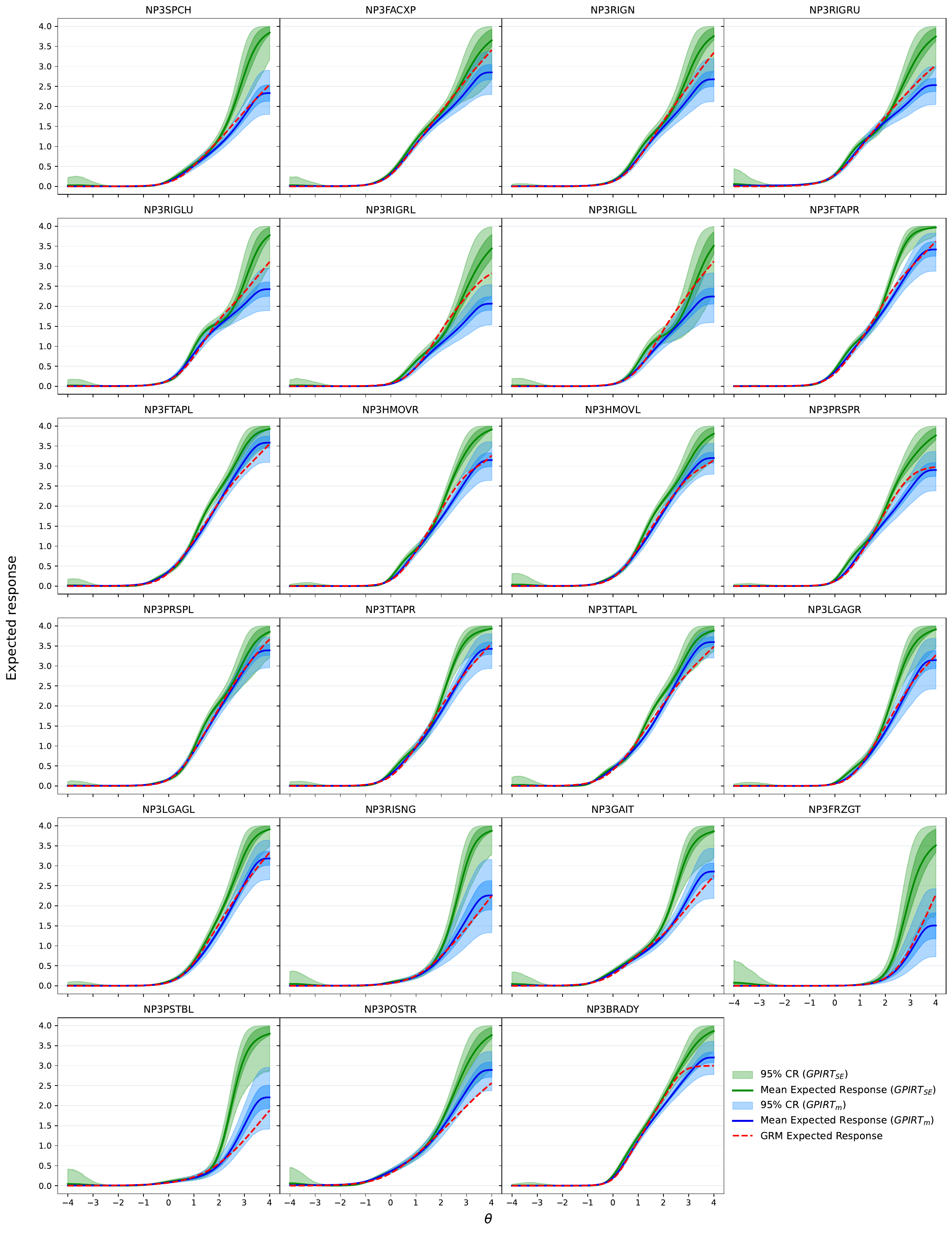}
    \caption{Expected response curves for non-tremor items from the MDS-UPDRS Part III data at the baseline visit for the GRM (red), $\text{GPIRT}_\text{m}$ (blue) and $\text{GPIRT}_\text{SE}$ models (green).}
    \label{fig:nontremore_exp_resp}
\end{figure}

Tables \ref{tab:mcmc_convergence_real} and \ref{tab:runtime_real} include convergence diagnostics and a runtime comparison for the MDS-UPDRS data at baseline visit. Figure \ref{fig:nontremore_exp_resp} shows the estimated expected response curves for the nontremor items from the MDS-UPDRS Part III. The recovered expected response curves exhibit more linear patterns for the GP-based models than is estimated in the tremor items.

\renewcommand{\arraystretch}{1.3}

\begin{table}[!h]
\caption{MCMC convergence diagnostics for the monotone GPIRT method on the MDS-UPDRS data for the baseline visit: mean $\hat{R}$ and mean ESS.}
\begin{center}
\begin{tabular}{cc|cccc}
\label{tab:mcmc_convergence_real}
Subgroup & Diagnostic &
$\boldsymbol{\alpha}$ & 
$\boldsymbol{\theta}$ &
$\boldsymbol{\beta}_0$ & 
$\mathcal{C}$ \\
\hline

\multirow{2}{*}{Tremor items}
&$\hat{R}$ & 1.00 & 1.00 & 1.00 & 1.00 \\
&ESS & 1856 & 1840 & 2027 & 1847 \\
\hline

\multirow{2}{*}{Nontremor items}
&$\hat{R}$ & 1.00 & 1.00 & 1.00 & 1.00 \\
&ESS & 1909 & 1906 & 1914 & 1887 \\
\hline
\end{tabular}
\end{center}
\end{table}

\begin{table}[!h]
\caption{Runtime comparison on the MDS-UPDRS data for the baseline visit.}
\begin{center}
\renewcommand{\arraystretch}{1.2}
\begin{tabular}{cc|c}
\label{tab:runtime_real}
Subgroup & Model  & Runtime \\
\hline

\multirow{3}{*}{Tremor items}
&GRM & $<$ 2 s \\ 
&{$\text{GPIRT}_{\text{m}}$} & 434 s \\ 
&{$\text{GPIRT}_{\text{SE}}$} & 489 s\\
\hline

\multirow{3}{*}{Nontremor items}
&GRM & $<$ 3 s \\ 
&{$\text{GPIRT}_{\text{m}}$} & 496 s\\ 
&{$\text{GPIRT}_{\text{SE}}$} & 1191 s\\

\hline
\end{tabular}
\renewcommand{\arraystretch}{1.0}
\end{center}
\end{table}

\section{$\text{GPIRT}_{\text{SE}}$ Implementation}
\label{app:gp_se_vi}

In the unconstrained model, the latent predictors are defined as 
\begin{align}
    &f_j(\theta) \sim GP(\mu_j(\theta), k_j(\theta, \theta')),\\
    &\mu_j(\theta) = \beta_{0j} + \beta_{1j}\theta, \\
    &k_j(\theta, \theta') = \tau_j^2\exp(-(\theta - \theta')^2),
\end{align}
where we include an item-specific linear mean function and SE kernel with lengthscale fixed to $1.0$ such that the latent $\theta$ are identifiable. Note that this may also be written as the addition of the parametric mean function and a zero-mean GP $f_j$. 

In this implementation, we do not include the hierarchical gap scale parameter $\gamma$ for the cutpoints $\mathcal{C}$, otherwise the parameterisation remains the same. The priors for the mean parameters are $\beta_{0j} \sim \mathcal{N}(0,1)$ and $\log\beta_{1j} \sim \mathcal{N}(0,1)$ to ensure an increasing mean function.

We employ the variational inference approach from \cite{hensman_scalable_2015} in the unconstrained GPIRT model. This method approximates the true posterior $p(\mathbf{f} \mid Y)$ over the GP using a conditional multivariate normal (MVN) posterior distribution marginalised over uncertainty in the model parameters, $q(\mathbf{f}\mid Y)$. Sparse inducing points are used in the optimisation of variational posterior parameters, speeding up inference. We assess uncertainty in the model parameters $\phi = \{\boldsymbol{\theta}, \boldsymbol{\beta}_0, \boldsymbol{\beta}_1, \mathcal{C}\}$ via the variational posterior $q_\psi(\boldsymbol{\theta}, \boldsymbol{\beta}_0, \boldsymbol{\beta}_1, \mathcal{C} \mid Y)$, where $q_\psi$ is a low-rank ($R=100$) MVN, allowing posterior correlations between the model parameters, including the cutpoints \(\mathcal C\), to be captured. We may then specify the approximate marginal posterior distribution, integrated over the model parameters, as 
\begin{equation}
    \label{eq:posterior-predictive}
     q(\mathbf{f} \mid Y) = \int q(\mathbf{f} \mid \boldsymbol{\theta}, \boldsymbol{\beta}_0, \boldsymbol{\beta}_1,Y)q_\psi(\boldsymbol{\theta}, \boldsymbol{\beta}_0, \boldsymbol{\beta}_1, \mathcal{C}|Y)d\boldsymbol{\theta} d\boldsymbol{\beta}_0d\boldsymbol{\beta}_1d\mathcal{C}.
\end{equation}
Although the cutpoints do not directly parameterise the GP, their dependence on the other model parameters is captured through the joint variational approximation.

In this approach, inducing variables are introduced to reduce computational complexity, with their variational distribution specified as \(q(\mathbf u)=\mathcal N(\mathbf{u}; \boldsymbol\mu,\Sigma)\), where \(\mathbf u=[u_1,\ldots,u_m]^\top\) represents the GP function values at \(m<N\) inducing locations.
We use $m=200$ inducing locations, fixed on a grid over the interval $[-4, 4]$. The locations of the inducing points were not learned, which we found to not impact performance in the unidimensional setting. 

\section{Sampling the derivative}
\label{app:derivative}

Using the variational inducing point approximation of the unconstrained posterior \citep{hensman_scalable_2015}, the joint posterior over $\mathbf{f}_j$ and $\mathbf{f}_j'$ is defined as,
\begin{equation}
    q\Bigg(\begin{bmatrix}
        {\mathbf{f}_j} \\[6pt]
        {\mathbf{f}_j'}
\end{bmatrix}\Bigg) \sim 
\mathcal{N} \Bigg(
  \begin{bmatrix}
        \mu_f\\[6pt]
        \mu_{f'}
    \end{bmatrix} , 
    \begin{bmatrix}
       \Sigma_f &  \Sigma_{ff'}\\[6pt]
    \Sigma_{f'f} & \Sigma_{f'f'}
    \end{bmatrix} 
    \Bigg).
\end{equation}
The posterior mean equations are explicitly defined as ,
\begin{align}
    &\mu_f = \beta_0 + \beta_1\boldsymbol{\theta} + K_{fu}K^{-1}_{uu}m_u,\\
    &\mu_{f'} = \beta_1 + K_{f'u}K^{-1}_{uu}m_u
\end{align}
while the posterior block covariances are, 
\begin{align}
    &\Sigma_{ff} = K_{ff} + K_{fu}K^{-1}_{uu}(S_u - K_{uu})(K_{fu}K^{-1}_{uu})^\top,\\
    &\Sigma_{ff'} = K_{ff'} + K_{fu}K^{-1}_{uu}(S_u - K_{uu})(K_{f'u}K^{-1}_{uu})^\top,\\
    &\Sigma_{f'f} = \Sigma_{ff'}^\top,\\
    &\Sigma_{f'f'} = K_{f'f'} + K_{f'u}K^{-1}_{uu}(S_u - K_{uu})(K_{f'u}K^{-1}_{uu})^\top.
\end{align} 
The kernel matrices for the function outputs are defined $K_{ff} = [cov(f(\theta_i), f(\theta_j))]_{i=1,j=1}^N \in \mathbb{R}^{N\times N}$, $K_{ff'} = [cov(f(\theta_i), f'(\theta_j))]_{i=1,j=1}^N \in \mathbb{R}^{N\times N}$, and $K_{f'f'} = [cov(f'(\theta_i), f'(\theta_j))]_{i=1,j=1}^N \in \mathbb{R}^{N\times N}$, while the remaining kernels represent covariance and cross-covariances of the inducing points $K_{uu} = [cov(f(Z_i), f(Z_j))]_{i=1,j=1}^M \in \mathbb{R}^{M\times M}$, $K_{fu} = [cov(f(\theta_i), f(Z_j))]_{i=1,\dots,N,j=1,\dots M} \in \mathbb{R}^{N\times M}$, and $K_{f'u} = [cov(f'(\theta_i), f(Z_j))]_{i=1,\dots, N,j=1, \dots, M} \in \mathbb{R}^{N\times M}$. Using the Squared Exponential kernel with fixed lengthscale $\ell=1.0$, the necessary kernel functions and derivatives are
\begin{align}
    &cov(f(\theta), f(\theta')) = k(\theta,\theta') =  \sigma^2\exp(-(\theta-\theta')^2)\\
    &cov(f'(\theta), f(\theta')) = \frac{\partial k(\theta,\theta')}{\partial \theta} = -(
    \theta-\theta')k(\theta, \theta') \\
    &cov(f'(\theta), f'(\theta')) = \frac{\partial^2k(\theta, \theta')}{\partial \theta \partial \theta'} = (1 - (\theta-\theta')^2)k(\theta, \theta'),
\end{align}
where the inducing input forms clearly follow.  
\section{Bayesian Multiple Comparisons}
\label{app:bayesian_multiple_comparisons}

In this work, we adapt the Bayesian multiple comparisons procedure described in \cite{benavoli_bayesian_2015}. We define the region of practical equivalence (ROPE) as the region in which the difference between $\text{ELPD}_{full}$ and $\text{ELPD}_{-j}$ was less than the amount $\epsilon$ per pointwise response. As the ELPD sums over the number of pointwise responses, $N(J-1)$ for the matched LOO comparison, we select the ROPE as the interval $[-\delta, \delta] = [-\epsilon N(J-1), \epsilon N(J-1)]$, where $\epsilon=0.0086$. If $\Delta\text{ELPD}_j$ falls within this interval the test concludes the full and reduced models are practically equivalent in terms of predictive performance, implying that the item does not contribute significant predictive information to the test set.

We approximate the posterior distribution of each $\Delta\text{ELPD}_j$ using a Normal distribution $\mathcal{N}(\mu_j, SE_j^2)$ \citep{sivula_uncertainty_2025}, where each $\mu_j =  \widehat{\Delta\text{ELPD}}_j$ and the estimated SE for an item is evaluated as in Eq. \eqref{eq:se-elpd}. We can then evaluate $p(\text{Full} > \text{Reduced}) = p(\Delta\text{ELPD}_j > \delta)$, $p(\text{ROPE}) = p(-\delta \leq \Delta\text{ELPD}_j \leq \delta)$, and $p(\text{Full} < \text{Reduced}) = p(\Delta\text{ELPD}_j < -\delta)$. The decision statement with the maximum probability is assigned to the item as the candidate hypothesis. 

To perform the multiple comparisons correction, we first sort the candidate hypotheses for the items by decreasing marginal probability. Unlike in \cite{benavoli_bayesian_2015}, we do not target uncertainty in pairwise differences using a Dirichlet process distribution, but rather target the aggregate ELPD differences. As such, 
we adapt the procedure by instead approximating the vector of $\Delta\text{ELPD} \sim \mathcal{N}(\widehat{\Delta\text{ELPD}}, \hat{\Sigma})$ as a joint multivariate normal distribution. The covariance between hypotheses is estimated using the SE definition, where the diagonal elements $\hat{\Sigma}_{jj}=SE_j^2$, while the off-diagonal elements are estimated via $\hat{\Sigma}_{jk} = SE_jSE_k\hat{r}_{jk}$ using the correlation $\hat{r}_{jk}$ between subject-level ELPD contributions. We draw MC samples from the joint multivariate normal, and for each ordered set of $\ell$ hypotheses compute the proportion of draws in which all $\ell$ statements are true. This estimates $P(H_1 \cap H_2 \cap \dots \cap H_\ell)$. The retained hypotheses are those with a joint probability exceeding $1-\gamma$ for  $\gamma=0.05$.

\end{document}